%% file: draft.tex
\documentclass[a4paper,11pt]{article}
\pdfoutput=1 

\usepackage{jheppub} 

\usepackage[T1]{fontenc} 
\DeclareSymbolFont{myletters}{OML}{ztmcm}{m}{it}
\DeclareMathSymbol{\uplambda}{\mathord}{myletters}{"15}
\usepackage{amsthm,amsmath,latexsym,amssymb,amsfonts,amscd}
\usepackage{amsmath}
\usepackage[normalem]{ulem}
\usepackage{mathtools}
\usepackage{natbib}
\usepackage{twistor}
\usepackage{lmodern} 
\usepackage{graphics,lscape,fancyhdr,array,stmaryrd,euscript}
\usepackage{hyperref}
\usepackage{stmaryrd}
\usepackage{changepage}
\usepackage{framed}
\usepackage{dsfont}
\usepackage{fancyhdr}
\usepackage{stmaryrd}

\usepackage{graphicx}
                \usepackage{tikz}
\usetikzlibrary{decorations.markings}
    \tikzset{middlearrow/.style={
        decoration={markings,
            mark= at position 0.75 with {\arrow{#1}} ,
        },
        postaction={decorate}
    }
}
\usepackage{mathrsfs} 
\usepackage{tikz-cd}
\usetikzlibrary{arrows.meta, automata,  
                positioning,
                quotes}
\usetikzlibrary{decorations.markings}
    \tikzset{middlearrow/.style={
        decoration={markings,
            mark= at position 0.75 with {\arrow{#1}} ,
        },
        postaction={decorate}
    }
}
 \usepackage{relsize}

\newcommand{\cR}{\mathcal{R}}

\newcommand{\tM}{\mathtt{M}}
\newcommand{\eps}{\epsilon}

\newcommand{\te}{\mathtt{e}}
\newcommand{\tE}{\mathtt{E}}
\newcommand{\ta}{\mathtt{a}}
\newcommand{\tH}{\mathtt{H}}

\newcommand{\ttb}{\mathtt{t}}

\newcommand{\cQ}{\mathcal{Q}}

\newcommand{\mass}{\text{mass}}

\newcommand{\Y}{\mathbb{Y}}
\newcommand{\floor}[1]{\left\lfloor #1 \right\rfloor}

\newcommand{\mg}{\mathfrak{g}}

\newcommand{\nn}{\nonumber}

\newcommand{\Obj}{\mathsf{Obj}}

\newcommand{\Lcal}{\mathcal{L}}
\newcommand{\cross}{\text{cross}}

\newcommand{\bmm}{\boldsymbol{m}}

\newcommand{\tp}{\mathtt{p}}

\title{\Large Higher-Spin Extensions of Higher-Form Symmetries: \\
A Brane Perspective}

\author[1]{Tung Tran}

\affiliation[1]{Department of Physics, College of Sciences, and Research Institute of Basic
  Science, \\ Kyung Hee University, Seoul 02447, Korea}

\emailAdd{tung.tran@khu.ac.kr}

\abstract{We study higher-spin extensions of higher-form symmetries in the frame-like formulation on constant-curvature and self-dual backgrounds. The corresponding charges associated with compact objects are defined using the pullback of target-space phase-space variables to the branes. Using a prescribed averaging over these variables, we find that no nontrivial net effective flux-induced charges survive for higher spins. On four-dimensional self-dual backgrounds, the conclusion is similar: higher-spin charges can be defined as functions of the pulled-back target-space phase-space variables, their net contributions after averaging reduce to those of ordinary \(p\)-form gauge fields. We then construct generalized topological operators associated with these charges and investigate their algebra. We also explore the implications of these generalized symmetries, including spontaneous symmetry breaking, a framework for computing correlation functions of extended operators, and a proposed approach to generalized soft theorems involving extended objects.
}

\begin{document} 
\maketitle
\flushbottom
\newpage

\section{Introduction}\label{intro}

Higher-spin gravity (HSG) is closely related to string theory and is often conjectured to emerge from its tensionless limit. Both frameworks naturally accommodate an infinite tower of fields, including fields carrying mixed-symmetry representations. For studies of mixed-symmetry fields in   spacetime, see e.g. \cite{Curtright:1980yk,Curtright:1980yj,Fradkin:1984ai,Aulakh:1986cb,Metsaev:1995re,West:2001as,West:2002jj,Deser:2001us,Deser:2003gw,Boulanger:2003vs,Bekaert:2004qos,Metsaev:2004ee,Metsaev:2005ar,Zinoviev:2003ix,Zinoviev:2008ze,Alkalaev:2006rw,Skvortsov:2006at,Ponomarev:2010st,Boulanger:2011se,Boulanger:2011qt,Metsaev:2021zdg,Boulanger:2024lwk,Basile:2024raj,Chen:2026usa} and references therein for a non-exhausted list. For related developments in string theory, see e.g. \cite{Bonelli:2003kh,Markou:2023ffh,Basile:2024uxn} and references therein.

If higher-spin gravity is to be incorporated into the broader framework of string theory, a natural question arises as to how extended objects -- such as strings and branes -- can be accommodated within its description. Several works have explored this connection from a first-quantized perspective; see e.g. \cite{Engquist:2005yt,Cho:2026mjp} and references therein.

To date, an explicit worldsheet formulation of HSG remains elusive, despite several attempts in this direction \cite{Bengtsson:1986ys,Pashnev:1997rm,Sagnotti:2003qa,Polyakov:2009pk,Eberhardt:2019ywk}. Two of the main challenges are realizing an infinite tower of states along the leading Regge trajectory (or a suitable degeneration thereof) and explicitly constructing the corresponding vertex operators (see e.g. \cite{Schlotterer:2010kk,Markou:2023ffh,Basile:2024uxn} for the case of conventional string theory). More fundamentally, the relation between HSG and string theory raises a question that is independent of any particular worldsheet formulation: can the conventional description of higher-spin symmetries in terms of local operators \cite{Eastwood:2002su,Vasiliev:2003ev} capture the full range of possible symmetry structures, or should one also consider their action on extended objects? A natural starting point for exploring this possibility is provided by higher-form symmetries \cite{Gaiotto:2014kfa}, which have found wide application in quantum field theory (see e.g. \cite{McGreevy:2022oyu,Gomes:2023ahz,Bhardwaj:2023kri} for reviews). In particular, they have shed light on phases and phase transitions beyond the Landau paradigm.

Unlike the zero-form symmetries which are associated with local, point-like operators, symmetries acting on extended objects are naturally described by higher-form symmetries, which may be either invertible or non-invertible. More precisely, when a $p$-form gauge field transforms trivially under Lorentz symmetry, it can be associated with a $(p-1)$-form global symmetry characterized by a conserved $p$-form current $J_p$ satisfying $d\ast J_p=0$. Integrating $\ast J_p$ over a codimension-$p$ submanifold $\Sigma_{d-p}\subset M_d$ then gives the corresponding charge, which defines a symmetry operator $U_q(\Sigma_{d-p})=e^{i\,q\,Q(\Sigma_{d-p})}$, whose expectation values are invariant under smooth deformations of $\Sigma_{d-p}$, provided that no charged operators are crossed in the process.

Although one might expect a mixed-symmetry extension of higher-form symmetries to follow straightforwardly, several subtleties make such an extension nontrivial:
\begin{itemize}
    \item[(i)] Massless higher-spin fields are well known to admit a covariant description only on a restricted class of backgrounds, such as constant-curvature spacetimes \cite{Fronsdal:1978rb,Fronsdal:1978vb} and self-dual spacetimes \cite{Krasnov:2021nsq,Tran:2025yzd,Misuna:2026has}. This restriction stems from their gauge symmetries: on more general backgrounds, gauge invariance is typically obstructed by curvature-dependent terms \cite{Aragone:1979hx}. 

    \item[(ii)] Defining symmetry operators, such as the Wilson operators $W_e$ and the 't Hooft operators $T_m$, requires contracting the fiber indices carried by mixed-symmetry fields. Doing so independently of the choice of local reference frame calls for additional geometric structures, such as Killing vectors or Killing tensors, and it is far from obvious how such a construction extends to higher-form symmetries. Consequently, even if extended objects charged under higher-spin symmetries can be defined in some way, giving them a clear geometric interpretation remains a challenge.
\end{itemize}
In summary, the existence and geometric interpretation of higher-form charges should depend strongly on the choice of background geometry and the representation carried by the higher-form currents.

In this work, we investigate higher-spin extensions of higher-form symmetries by pulling back the gauge fields of the frame-like formulation to the worldvolumes of charged branes. This provides a geometric interpretation of the auxiliary variables used to contract the fiber indices: they are identified with conjugate momenta on the cotangent bundle of the target space, which become worldvolume phase-space variables upon pullback. We then introduce a prescribed averaging over these variables to obtain effective charges. If formulated covariantly, as we shall see, the resulting charges depend sensitively on the background geometry and the choice of averaging prescription, thereby imposing nontrivial restrictions on the higher-spin contributions. We find that the effective flux-induced charges generally vanish for higher spins. This suggests that the effects of higher-spin fields on higher-form symmetries cannot generally be captured at the level of charges alone. Rather, their contributions should be investigated at the level of interactions, where nontrivial higher-spin effects may emerge in the context of higher-form symmetries.

This work is organized as follows.
\begin{itemize}
   \item[1.] Section \ref{sec:2} reviews several actions for higher-spin fields on constant-curvature backgrounds and derives the corresponding Noether charges. It also recalls that, within the conventional framework based on Killing or conformal Killing tensors, higher-spin symmetries generally remain in the 0-form sector.

    \item[2.] Section \ref{sec:3} suggests a brane-inspired interpretation of the auxiliary variables used to contract the fiber indices of higher-spin frame fields. In the present setting, we identify these variables with mode expansions of the conjugate momenta on the cotangent bundle $T^*M_d$, pulled back to the brane, where they serve as worldvolume variables. We then define higher-spin charges as functions of these variables and introduce a prescribed averaging over them to obtain effective numerical charges. We find that nonvanishing contributions arise only from representations associated with Young diagrams of the form $\Y(1^p)$, which correspond to ordinary $p$-form gauge fields. Thus, although higher-spin charges can be defined before averaging, no nontrivial effective higher-spin charges survive this prescription. 

    \item[3.] Section \ref{sec:4} narrows  our discussion to four-dimensional self-dual Ricci-flat backgrounds, for which one chiral component of the Weyl tensor vanishes. We consider higher-form gauge fields transforming in chiral representations and show that flatness of the corresponding chiral background connection permits a consistent, albeit restricted, notion of non-abelian gerbes. We also examine the effective flux-induced charges associated with these representations and find a similar result to that of Section \ref{sec:3}: non-vanishing effective charges arise only for ordinary $p$-forms.

\item[4.] Section \ref{sec:5} studies generalized symmetry operators, including the mixed-symmetry extensions of Wilson and 't Hooft lines, and investigates their operator algebras. We also discuss simple examples of higher-form symmetries in the presence of defects. 

\item[5.] Section \ref{sec:6} explores several physical aspects of higher-form symmetries with the focus on spontaneous symmetry breaking, correlation functions of extended operators, and generalized soft theorems. We discuss spontaneous symmetry breaking and develop a perturbative framework for computing correlation functions of extended operators, which can probe aspects of the theory beyond conventional scattering observables. In this context, nontrivial correlation functions can be considered for generic mixed-symmetry representations, without the restrictions encountered in the construction of effective flux-induced charges. We then derive the corresponding Ward identities and propose an ansatz for soft theorems involving extended objects. Although this ansatz is not unique, it reproduces the standard Weinberg soft theorem in the 0-form limit. 

\item[6.] We conclude with some remarks in Section \ref{sec:discussion}. There are also some appendices that provide further details and support the arguments presented in the main text.
\end{itemize}

\paragraph{Notations.} Throughout, we use $\te^a$ to denote the background vielbein (or soldering form), and $\tE_a$ its inverse. A $p$-form gauge field carrying a Young symmetry $\Y$ is denoted by $\omega_p^{\Y}$, where $\Y=(s_1,s_2,\ldots,\nu)$ symbolically specifies the corresponding Young tableau in the symmetric convention. However, when we write $\Y(1^m)$, we mean $\Y(1,\dots,1)$ where the 1 entries appear $m$ times. The number of rows $\nu$ is taken to be $\nu=\floor{\frac{d-2}{2}}$ for massless fields and $\nu=\floor{\frac{d-1}{2}}$ for massive fields, determined by the corresponding Wigner little groups and the identification of dual representations under Hodge duality. Here, the frame indices $a,b=1,\ldots,d$ in, for example, $\varphi^{a(s),b(t)}$, are tangent-space indices. Unless otherwise stated, we assume that the fields are traceless in each group of the frame indices, e.g. $(\omega_p)^a{}_{abc,fgmn}=0$ so that they furnish irreducible representations of the local Lorentz algebra. We adopt the shorthand notation $a(s)=a_1\cdots a_s$ for symmetrized collections of indices, with unit weight symmetrization, e.g. $A_aB_a=\frac12(A_{a_1}B_{a_2}+A_{a_2}B_{a_1})$. Likewise, $A_{[a}B_{b]}=\frac{1}{2}\big(A_aB_b-A_bB_a\big)$ etc. 

The table below summarizes the types of symmetries, currents, and charge operators associated with a $p$-form gauge field (denoted by $\omega_p$) considered in this work.

\begin{table}[ht!]
    \centering
    \renewcommand{\arraystretch}{1.3}
    \begin{tabular}{l|c|c|c|c}
        Symmetry & Degree & Current & Charge & Charged operators \\ \hline\hline
        Noether  & $p-1$ & $J_p$ & $Q=\int_{\Sigma_{d-p}}\ast J_p$ & $(p-1)$-branes\\
        Electric & $p$ & $\cF(\omega_p)$ & $Q_e=\int_{\Sigma_{d-p-1}}\ast\cF(\omega_p)$ & $W_e(\Sigma_p)$\\
        Magnetic & $d-p-2$ & $\ast\cF(\omega_p)$ & $Q_m=\int_{\Sigma_{p+1}}\cF(\omega_p)$ & $T_m(\Sigma_{d-p-2})$\\ \hline
    \end{tabular}
\end{table}
\noindent The concepts appearing in the table will be defined progressively throughout the work.

\section{Higher-spin charges via Noether couplings}\label{sec:2}

This section reviews the definition of higher-spin charges through Noether's couplings on constant-curvature backgrounds. We emphasize that their geometric realization within the conventional framework, which relies on Killing or conformal Killing tensors, is generally restricted to the 0-form symmetry sector.
\subsection{Actions for free higher-spin fields}\label{sec: free action}
Let us first recall how Fronsdal fields can be incorporated into the frame-like
formulation (see \cite{Didenko:2014dwa,Ponomarev:2022vjb} for a review).
Consider a one-form field $h^{a(s-1)}=h_\mu^{a(s-1)}dx^\mu$, traceless in its
fiber indices. Once its form index is converted into a fiber index with the
inverse vielbein $\tE^a$, the field $h^{a(s-1)}$ decomposes into irreducible
Lorentz components $\Y(s)\oplus\Y(s-1,1)\oplus\Y(s-2)$. The symmetric
components $\Y(s)\oplus\Y(s-2)$ together make up the double-traceless Fronsdal
field of the metric-like formulation, while the hook component $\Y(s-1,1)$
plays the role of a Stueckelberg field. It can be gauged away using the
algebraic shift symmetry that enters the gauge transformation of
$h^{a(s-1)}$ through the background vielbein $\te^a$:
\begin{align}
    \delta h^{a(s-1)}
    =\nabla\xi^{a(s-1)}
    -\te_c\,\xi^{a(s-1),c}\,.
\end{align}
Here $\nabla$ is the background Lorentz-covariant derivative. The gauge
parameter $\xi^{a(s-1)}$ is symmetric and traceless, and it reproduces the
traceless gauge parameter of the Fronsdal field. The parameter
$\xi^{a(s-1),b}$ is traceless with hook symmetry $\Y(s-1,1)$, so it has
exactly the Lorentz content of the hook component of $h^{a(s-1)}$. It acts on
that component by an algebraic shift and can therefore be used to set it to
zero, provided that the corresponding transformation is indeed a symmetry of the action or equations of motion.

\paragraph{Flat space.} Let us now consider the following simple action \cite{Ponomarev:2022vjb}:
\begin{align}\label{action 1 flat}
    S_1^{\rm flat}[h,\Omega]=\int_{M_d}
    \left(
    dh^{a f(s-2)}
    -\frac12\te_m\,\Omega^{a f(s-2),m}
    \right)
    \Omega^b{}_{f(s-2),}{}^c\,
    \cE^{n_4\dots n_d}
    \epsilon_{abc\,n_4\dots n_d}\,,
\end{align}
which describes a free massless higher-spin field in flat spacetime. Here, we have set $\nabla=d$, and introduced $\Omega^{a(s-1),b}$ as an auxiliary field generalizing the spin connection, transforming as $\delta\Omega^{a(s-1),b}=d\xi^{a(s-1),b}$. In the above, we have used the shorthand notation
\begin{align}
    \cE^{a[m]}\equiv \cE^{a_1\dots a_m}
    :=\te^{a_1}\wedge\dots\wedge\te^{a_m}\,.
\end{align}
At this point, it is worth pausing to emphasize a simple but important fact.
Attempts to extend the flat-space formulation to even slightly more general
backgrounds, such as Ricci-flat ones, run into curvature obstructions of the
form $\cR_a{}^b\,\xi_{ba(s-2)}$, where $\cR^{ab}$ is the Riemann curvature
two-form. However, the absence of a covariant description on such backgrounds
does not by itself rule out higher-spin degrees of freedom: these may still be
realized consistently in a formulation that is not manifestly Lorentz
covariant.\footnote{See e.g. \cite{Mitra:2025vtd} for a recent construction
of higher-spin fields on a Lifshitz-deformed AdS background.}

\paragraph{AdS spacetime.} Moving away from flat spacetime, we examine another spacetime with constant curvature, which is the anti-de Sitter (AdS) spacetime. Due to the non-vanishing background curvature, the covariant exterior derivative is no longer nilpotent, $\nabla^2\neq 0$. Its action on a $p$-form frame field is given by
\begin{align}
    \nabla^2\omega_p^{ab\dots}
    =-\big(
    \te^a\wedge\te_m\wedge\omega_p^{mb\dots}
    +\dots
    \big)\,.
\end{align}
Working in convention where the AdS radius is set to unity, a minimal modification of the flat-space action \eqref{action 1 flat} that restores gauge invariance in AdS is
\begin{align}
    S^{\rm AdS}_1[\Omega,h]=\int_{M_d}& \Big(\nabla h^{af(s-2)}-\frac{1}{2}\te_m\Omega^{af(s-2),m}\Big)\Omega^b{}_{f(s-2),}{}^c\cE^{n_4\dots n_d}\epsilon_{abc\,n_4\dots n_d}\nn\\
    &+\frac{s(d+s-4)}{2(d-2)}\int_{M_d} h^{af(s-2)}h^b{}_{f(s-2)}\cE^{n_3\dots n_d}\epsilon_{ab\,n_3\dots n_d}\,.
\end{align}
This action is invariant under the gauge transformations
\begin{align}
    \delta h^{a(s-1)}&=\nabla \xi^{a(s-1)}-\te_m\xi^{a(s-1),m},\\
    \delta \Omega^{a(s-1),b}&=\nabla \xi^{a(s-1),b}-\frac{(s-1)(d+s-4)}{d-2}\Big(\te^b\xi^{a(s-1)}-\te^a\xi^{a(s-2)b}\Big)\nn\\
    &\qquad +\frac{(s-1)(s-2)}{d-2}\Big[\te_m\xi^{a(s-2)m}\eta^{ab}-\te_m\xi^{a(s-3)mb}\eta^{aa}\Big]\,,
\end{align}
where $\eta^{ab}$ is the invariant metric in the frame. 

Using gauge invariance as a guiding principle, one can also construct an action for a massive spin-$s$ field by introducing a tower of massless fields with spins ranging from zero to $s$ -- a slightly different organization compared to Singh-Hagen \cite{Singh:1974qz}. Together, these fields describe a single massive spin-$s$ degree of freedom, while retaining a manifest gauge symmetry through the introduction of appropriate Stueckelberg fields \cite{Zinoviev:2008ze}. In this setting, the kinetic terms read 
\begin{subequations}\label{eq:kineticPhiOmega}
    \begin{align}
    \begin{split}
    \Lcal_{s\geq 2}&=\sum_{k=2}^s\Big(\nabla h^{a f(k-2)}-\frac{1}{2}\te_{m}\,\omega^{af(k-2),m}\Big)\omega^{b\quad \quad \ \ c}_{\ f(k-2),}\cE^{n_4\dots n_d}\eps_{abc \,n_4\ldots n_d}\,,
    \end{split}\\
    \Lcal_{1}&=\Big(\nabla A-\frac{1}{2}\te_p\te_q\,F^{pq}\Big)F^{ab}\cE^{n_3\dots n_d}\epsilon_{ab\,n_3\ldots n_d}\,,\\
    \Lcal_0&=\Big(\nabla \varphi -\frac{1}{2}\te_k\,\pi^k\Big)\pi^a\cE^{n_2\dots n_d}\eps_{a\,n_2\ldots n_d}\,,
    \end{align}
\end{subequations}
\normalsize
where $\{A,h^{a(s-1)},\omega^{a(s-1),m}\}$ are one-forms and $\{\varphi,\pi_k,F_{ab}\}$ are zero-form fields. Similar to the massless, we also have the curvature-induced mass terms
\begin{align}
    \Lcal_{\mass}&=
    \Big[\sum_{k\geq 2}\alpha_{s,k}\,h^{af(k-2)}h^b{}_{f(k-2)}+\alpha_{s,0}\,\varphi^2\te^a\te^b\Big]\cE^{n_3\dots n_d}\eps_{ab\, n_3\ldots n_d}\,.
\end{align}
However, a new feature of the massive case is the appearance of so-called cross terms, 
\begin{align}
    \begin{split}
    \Lcal_{\cross}=&\sum_{k=3}^s\Big(\beta_{s,k}^{(1)}h_{q(k-2)}\omega^{q(k-2)a,b}+\beta_{s,k}^{(2)}\,h^{aq(k-2)}\omega_{q(k-2),}{}^b\Big)\cE^{n_3\dots  n_d}\eps_{ab\, n_3\ldots n_d}\\
    &+\Big(\gamma_{s,1}^{(1)}\omega^{a,b}\,A+\gamma_{s,1}^{(2)}h^cF_c{}^a\te^b\Big)\cE^{n_3\dots  n_d}\eps_{ab\, n_3\ldots n_d}\\
    &+\Big(\zeta_{s,0}^{(1)} A\pi^a\te^b+\zeta_{s,0}^{(2)}\varphi h^a\te^b\Big)\cE^{n_3\dots  n_d}\eps_{ab\, n_3\ldots n_d}\,,
    \end{split}
\end{align}
which couple fields of different spins in the tower. These terms are essential for consistently assembling the massless fields into a single massive spin-$s$ multiplet while preserving gauge invariance.

The total Lagrangian $\Lcal_{\text{tot}}=\sum_{k=2}^s\Lcal_k+\Lcal_1+\Lcal_0+\Lcal_{\cross}+\Lcal_{\mass}$ is invariant under the following gauge transformations
\begin{subequations}
\begin{align}
    \begin{split}
    \delta h^{ a(k)}&=\nabla\xi^{a(k)}-\te_b\xi^{a(k),b}+\bmm_{k+1}\te_b\xi^{b a(k)}+\bmm_{k}^{(1)}\te^{ a}\xi^{a(k-1)}+\bmm_k^{(2)}\te_b\xi^{ba(k-2)}\eta^{aa}\,,
    \end{split}\\
    \delta h^a&=\nabla\xi^a-\te_b\xi^{a,b}+\bmm_2^{(1)}\te_b\xi^{ba}+\bmm_2^{(2)}\xi\te^a\,,\\
    \delta A&=\nabla\xi+\bmm_1\xi_a\te^a\,,\\
    \delta \varphi&=\bmm_0\xi\,,
\end{align}
\end{subequations}
for physical fields, and
\begin{subequations}
\begin{align}
    \begin{split}
    \delta \omega^{ a(k),b}&=\nabla\xi^{a(k),b}+\Big(\tM_{k+1}^{(1)}\xi^{a(k)c,b}+\tM_{k+1}^{(2)}\xi^{a(k)b,c}\Big)\te_c\nn\\
    &+\tM_k^{(1)}\te^{a}\xi^{a(k-1),b}+\tM_k^{(2)}\eta^{ab}\xi^{a(k-1),c}\te_c+\tM_k^{(3)}\eta^{aa}\xi^{a(k-2)c,b}\te_c+\tM_k^{(4)}\eta^{aa}\xi^{a(k-2)b,c}\te_c\\
    &+c_{k}^{(1)}\te^b\xi^{a(k)}+c_k^{(2)}\te^a\xi^{a(k-1)b}+c_k^{(3)}\eta^{ab}\xi^{a(k-1)c}\te_c+c_k^{(4)}\eta^{aa}\xi^{a(k-2)bc}\te_c\,,
    \end{split}\\
    \delta \omega^{ a,b}&=\nabla\xi^{a,b}+c_1\xi^{[a}\te^{b]}\,,\\
   \delta F^{a,b}&=\tM_2 \xi^{a,b}\,,\\
    \delta \pi^a&=\tM_0\xi^a\,,
\end{align}
\end{subequations}
for auxiliary fields. The explicit values of the coefficients $\{\alpha_{m,n},\beta_{p,q},\gamma_{a,b},\zeta_{i,j},\boldsymbol{m}_k,\tM_{n},c_k^{(m)}\}$ can be found in \cite{Zinoviev:2008ze}. Here, we only wish to emphasize that the representations carried by the fields play a crucial role in determining how the associated charges can be defined. 

\subsection{Geometric realization of Noether charges}
So far, we have mainly used one-form gauge fields to formulate actions for higher-spin fields. We now show how these fields give rise to 0-form symmetries, in the spirit of \cite{Gaiotto:2014kfa}.

Since the algebraic shift symmetry used to remove the unwanted components of $h^{a(s-1)}$ does not contribute, the variation of the action under the differential part of the gauge transformation, $\delta h^{a(s-1)}=\nabla\xi^{a(s-1)}$, takes the form\footnote{If one insists on preserving the algebraic shift symmetry, one may consider a somewhat \emph{ad hoc} form of Noether coupling, given by
\begin{align}\label{ad hoc Noether}
S^{\rm ad\,hoc}_{\rm Noether}=\int_{M_d}\ast J_{\boldsymbol{1};a(s-1)}\wedge\Big(h^{a(s-1)}-\Omega^{a(s-1),b}x_b\Big)\,.
\end{align}
Under the algebraic shift transformations $\delta h^{a(s-1)}=-e_b\,\xi^{a(s-1),b}\,,
\delta\Omega^{a(s-1),b}=\nabla\xi^{a(s-1),b}$, 
the expression in parentheses transforms as
\begin{align*}
\delta\Big(h^{a(s-1)}-\Omega^{a(s-1),b}x_b\Big)
=-\nabla\big(x_b\xi^{a(s-1),b}\big)
+\xi^{a(s-1),b}(\nabla x_b-e_b)\,.
\end{align*}
In flat space with Cartesian coordinates, $\nabla=d$ and $e_b=dx_b$, so that $\nabla x_b=e_b$ and the transformation reduces to a total derivative. Upon integration by parts, the invariance of the coupling then follows from the conservation law $d\ast J_{\boldsymbol{1}}=0$. However, this coupling depends explicitly on the choice of coordinate origin. Under a translation $x_b\to x_b+a_b$, it acquires the additional term
\begin{align*}
-\int_{M_d}\ast J_{\boldsymbol{1};a(s-1)}\wedge\Omega^{a(s-1),b}a_b\,,
\end{align*}
which is itself invariant under the algebraic shift transformation, up to boundary terms. Thus, although this construction preserves the algebraic shift symmetry, it does not preserve translation invariance.}
\begin{align}
    \delta S=\int_{M_d} \ast J_{\boldsymbol{1};a(s-1)}\wedge \nabla \xi^{a(s-1)}\,,
\end{align}
which defines the Noether current $J_{\boldsymbol{1};a(s-1)}\equiv J_{\mu;a(s-1)}\,dx^{\mu}$. This is a one-form current associated with a 0-form symmetry, since the gauge parameter $\xi^{a(s-1)}$ is a 0-form. By doing integrating by parts, we find that $J_{\boldsymbol{1};a(s-1)}$ is conserved. 

On a constant-time slice $\Sigma_{d-1}$, the associated charge
\begin{align}\label{eq:charge-massless}
    Q_{a(s-1)}^{\rm massless}=\int_{\Sigma_{d-1}}\ast J_{\boldsymbol{1};a(s-1)}
\end{align}
then generates the corresponding global symmetry.

In the massive case discussed above, gauge invariance is maintained by introducing a tower of massless fields with spins ranging from $0$ to $s$. Naively, one would then expect each field of nonzero spin to contribute to the charge, giving
\begin{align}
    Q^{\rm massive}_s=\sum_{r=1}^{s}\int_{\Sigma_{d-1}}\ast J_{\boldsymbol{1};a(r-1)}\,.
\end{align}
This expression, however, is ill-defined, since the terms in the sum carry different numbers of free indices.

To give $Q$ a well-defined geometric interpretation, we may introduce a rank-$(s-1)$ Killing tensor or conformal Killing tensor, satisfying\footnote{Note that in constant-curvature spacetimes, Killing and conformal Killing tensors can be constructed from symmetrized products of Killing and conformal Killing vectors, respectively.}
\begin{subequations}
    \begin{align}
    \nabla^{(\mu}K^{\nu(s-1))}&=0\,, &\text{Killing}\,,\\
    \nabla^{(\mu}K^{\nu(s-1))}-\text{traces}&=0\,, &\text{conformal Killing}\,.
    \end{align}
\end{subequations}
Contracting $K^{a(s-1)}$ with the current in \eqref{eq:charge-massless}, we can define
\begin{align}
    Q_s^{\rm massless}:=\int_{\Sigma_{d-1}}\ast J^0_{a(s-1)}\,K^{a(s-1)}\,,
\end{align}
as a higher-spin charge in the massless case and
\begin{align}
    Q_s^{\rm massive}=\sum_{r=1}^sQ_r^{\rm massless}\,,
\end{align}
as the charge in the massive case. 

In the above, the use of (conformal) Killing tensors is motivated by the conservation equation
\begin{align}
    \nabla\ast J_{\boldsymbol{1}a(s-1)}=0\quad \Leftrightarrow\quad \nabla^\mu J_{\mu a(s-1)}=0\,,
\end{align}
which, together with the (conformal) Killing equation, ensures the conservation of the contracted current under the appropriate conditions. 

At this point, one can already foresee a difficulty in extending the above picture to mixed-symmetry currents. In particular, for totally symmetric currents, the contraction $J^{\mu a(s-1)}\nabla_\mu K_{a(s-1)}$ vanishes by virtue of the symmetry of $J$ and the Killing-tensor equation. For mixed-symmetry currents, however, the corresponding tensorial objects $K_{a(t_1),b(t_2),\ldots}$ are no longer ordinary Killing tensors. Instead, one must require them to be covariantly constant, $\nabla K=0$, which turns out to be a rather restrictive condition. This also applies to $p$-form gauge fields, which are associated with $(p-1)$-form symmetries. Consequently, for ordinary higher-spin symmetries on constant-curvature backgrounds to admit a well-defined geometric interpretation, they must be 0-form symmetries, and their associated currents must be totally symmetric.

\section{Branes and a near-brane Gauss law}\label{sec:3}
This section provides a geometric interpretation of the auxiliary variables used to contract the fiber indices of higher-spin frame fields, based on the Hamiltonian formulation of the worldvolume dynamics. We then discuss a limitation of the conventional Noether coupling, which is related to the non-unitarity problem in higher-spin interactions and can be traced to the competing scaling behaviors of the current and the higher-spin source. We also consider a near-brane Gauss law, in which bulk gauge fields—or, more precisely, the electric components of their field strengths—may induce charges on membranes embedded in the target space. Finally, we introduce a prescription for averaging over the auxiliary variables to define effective flux-induced charges and examine the resulting restrictions on their spin dependence.

\subsection{Worldvolume phase space}

In what follows, let $T^*M_d$ denote the cotangent bundle over $M_d$, naturally endowed with the symplectic structure $\omega_{\boldsymbol{2}}=dP_{\mu}\wedge dX^{\mu}$. The phase space is quantized as
\begin{align}
    [X^{\mu},P_{\nu}]=i\,\delta^{\mu}{}_{\nu}\,.
\end{align}
In momentum representation, $(\hat P,\hat X)$ operators act as $\hat P_{\mu}=P_{\mu}$ and $\hat X^{\mu}=i\frac{\partial}{\partial P_{\mu}}$. A bulk field evaluated at a spacetime point $x$ is understood as a function on the cotangent bundle, with arguments $(x,P)$. That is, we treat the parameter $x^{\mu}$ appearing in $\omega_p^{\Y}(x)$ as an external kinematic variable specifying the spacetime location of the field rather than a phase space variable itself. From this perspective, $P_{\mu}$ plays the role of an auxiliary variable: the free Lorentz indices of $\omega_p^{\Y}$ are encoded in monomials of $P_a=\tE_a{}^{\mu}P_{\mu}$, where $\tE_a{}^{\mu}$ is the inverse vielbein. With this, the auxiliary variables often introduced to contract free Lorentz indices admit a natural geometric interpretation as fiber coordinates on $T^*M_d$.

To go beyond an empty space, let us populate the target manifold with some $p$-branes whose worldvolumes are denoted by $\Sigma_{p+1}$. In the Hamiltonian formulation, their dynamics are described by the action\footnote{See Appendix \ref{app:worldvolume} for a short review.}
\begin{align}\label{eq: brane action}
    S[X,P,\lambda]=\int_{\Sigma_{p+1}}d\tau\,d^{p}\sigma\,
    \Big(P_{\mu}\dot X^{\mu}
    -\frac{\lambda}{2}\big(P^2+T^2\det(g_{ij})\big)
    -\lambda^i\,P_{\mu}\p_iX^{\mu}\Big)\,,
\end{align}
where $\lambda,\lambda^i$ are Lagrange multipliers and $X^{\mu}(\tau,\sigma^i):\Sigma_{p+1}\to M_d$ is the embedding map from the worldvolume to the target space. In the above $T$ is the tension of the brane, and one can view $T^2\det(g_{ij})$ as the mass squared of the membrane. Note that the formal tensionless (or massless) limit of the brane is degenerate and can be interpreted as a family of massless particle worldlines, subject to the constraint $P_\mu\partial_i X^\mu\approx 0$.

The Hamiltonian formulation provides a natural geometric interpretation of $P_{\mu}$ carried by the brane. In particular, we can regard $P_{\mu}(\tau,\sigma)$ as a section of the pullback cotangent bundle $X^*(T^*M_d)\to\Sigma_{p+1}$ induced by the embedding. Consequently, the pair $(X^{\mu},P_{\mu})$ defines a lift of the embedding to the cotangent bundle,
\begin{align}
    (X,P):\ \Sigma_{p+1}\longrightarrow T^*M_d\,,
\end{align}
which covers $X$. From this perspective, the kinetic term in the worldvolume action is precisely the pullback of the canonical one-form $\theta_{\boldsymbol{1}}=P_{\mu}\,dX^{\mu}$, whose exterior derivative gives the symplectic form $\omega_{\boldsymbol{2}}$. The phase-space structure on the worldvolume is therefore inherited from the canonical symplectic geometry of the target cotangent bundle.

We do not attempt to quantize the brane or to study its full worldvolume dynamics, which is a difficult problem in its own right (see e.g. \cite{Collins:1976eg}). Rather, we use the brane phase space to identify the geometric origin of the variables $P$ introduced above to describe spin. Indeed, the equal time canonical brackets following from the brane action,
\begin{align}
    \{X^{\mu}(\sigma),P_{\nu}(\sigma')\}
    =\delta^{\mu}{}_{\nu}\,\delta^{(p)}(\sigma-\sigma')\,,
\end{align}
indicate that each spatial point of the brane carries a copy of the cotangent phase space $T^*M_d$.

If the embedded branes are compact, $P_\mu(\tau,\sigma)$ can be expanded in modes on the spatial slice of the worldvolume, as for strings. Schematically,
\begin{align}\label{P modes}
    P_{\mu}(\tau,\sigma)\propto p_{\mu}(\tau)
    +\sum_{n\neq 0}P_{\mu}^{(n)}(\tau,\sigma)\,.
\end{align}
The zero mode $p_\mu$ is the total momentum of the brane, conjugate to its centre-of-mass position $x^\mu$, while each non-zero mode $P^{(n)}(\tau,\sigma)$ takes values in another copy of the same cotangent fiber.\footnote{One may regard the modes at each level $n$ as a separate set of oscillators, which, together with $X^{\mu}_{(n)}$, generate an $Sp(2N,\mathbb R)$ algebra for $N$ levels (see e.g.~\cite{Bonelli:2003kh,Markou:2023ffh,Basile:2024uxn}). Note, however, that since the number of rows of $\Y$ is bounded by the spacetime dimension, there are typically more oscillators available than needed, and only some of them are contracted.} A mixed-symmetry field with
$\Y=(s_1,\dots,s_\nu)$ can therefore be contracted with momentum modes of
different levels, e.g. $\omega^{ab,c}\,P_{a}^{(1)}P_{b}^{(1)}P_{c}^{(2)}$, in
analogy with the Young projected state $\mathbf{P}_{2,1}\big[\alpha_{-1}^{a}\alpha_{-1}^{b}\alpha_{-2}^c\big]|0\rangle$ of string
theory (see e.g. \cite{Bonelli:2003kh,Markou:2023ffh,Basile:2024uxn} for recent studies). In what follows, whenever we write $\Y(P)$, it is understood to be the corresponding monomial in terms of $P^{(n)}_a$. This construction is similar in spirit to the approaches considered in \cite{Bonelli:2003kh,Markou:2023ffh,Basile:2024uxn}.

\subsection{Induced charges from a near-brane Gauss law}

Having populated $M_d$ with $p$-branes, we can couple the bulk gauge fields to them through a Wess--Zumino term, 
\begin{align}
    S_{\rm WZ}&=\int_{\Sigma_{p+1}}X^*\,\omega_{p+1}
    =\frac{1}{(p+1)!}\int d\tau\,d^{p}\sigma\;
      \{X^{\mu_1},\dots,X^{\mu_{p+1}}\}\,
      \omega_{\mu_1\dots\mu_{p+1}}(X)\,,
\end{align}
where
\begin{align}
    \{X^{\mu_1},\dots,X^{\mu_{p+1}}\}
    :=\epsilon^{\ta_1\dots \ta_{p+1}}\,
      \partial_{\ta_1}X^{\mu_1}\cdots
      \partial_{\ta_{p+1}}X^{\mu_{p+1}}
\end{align}
denotes the Nambu bracket on the worldvolume.\footnote{For a review of $p$-brane actions and
their Wess--Zumino couplings to background $(p+1)$-form fields, see e.g.~\cite{Gomes:2023ahz} as well as \cite{Duff:1996zn}.} Upon introducing the Poincaré dual current of the embedded worldvolume,
\begin{align}\label{Poincare delta}
    \ast J_{\rm Noether}(x)&=\delta_{d-p-1}(\Sigma_{p+1})\nn\\
    &=\frac{\epsilon_{\mu_1\dots\mu_d}}
    {(p+1)!(d-p-1)!}\int_{\Sigma_{p+1}}\!\!\!\!
      \{X^{\mu_1},\dots,X^{\mu_{p+1}}\}
      \delta^{(d)}\big(x-X(\sigma)\big)\;
      dx^{\mu_{p+2}}\wedge\ldots\wedge dx^{\mu_d}\,,
\end{align}
the Wess--Zumino term can be recast as the conventional Noether coupling between the bulk field and its associated current $S_{\rm WZ}=\int_{M_d}\omega_{p+1}\wedge\ast J_{\rm Noether}$. With this in mind, we can describe the charged brane in terms of its Poincaré-dual current, $\ast J_{p+1}=\delta_{d-p-1}(\Sigma_{p+1})$. 
Its extension to higher-spin fields, however, encounters the familiar unitarity obstruction since the coupling is formulated in terms of the source rather than the response. Indeed, on a worldvolume of fixed dimension $p+1$, the coupling requires
\begin{align}
    \Delta_{\varphi}+\Delta_J=p+1\,,
\end{align}
where $\varphi$ denotes the source and $J$ the corresponding current. As the number of derivatives increases in the higher-spin extension, this scaling relation forces the dimensions of the two quantities into tension with their respective unitarity bounds.

\paragraph{A near-brane Gauss law.} In what follows, let us consider a bulk
gauge field $\omega_{q}^{\Y}$ in the vicinity of a $p$-brane, with the corresponding $(q+1)$-form field
strength
\begin{align}
    \cF^{\Y}(\omega_q)=\nabla\,\omega_{q}^{\Y}\,.
\end{align}
The worldvolume and
the radial direction pointing away from it span a region of $p+2$ dimensions
inside $M_d$. With this in mind, we parametrize the coordinates of $M_d$ as
\begin{align}
    x^{\mu}=(x^{m},\,r,\,y^{\hat n})\,,
    \qquad m=0,1,\dots,p\,,
    \qquad \hat n=p+2,\dots,d-1\,,
    \label{eq:split}
\end{align}
where $x^m$ are adapted to the worldvolume, $r\geq0$ is the radial distance from
the brane, and $y^{\hat n}$ coordinatize the sphere $S^{d-p-2}$ of
directions transverse to it. 

Relative to the hypersurfaces of constant $r$, the field strength admits a decomposition into components with and without a radial leg,
\begin{align}
    \cF=dr\wedge E_{\boldsymbol{q}}+B_{\boldsymbol{q+1}}\,,
    \qquad
    E_{m[q]}=\cF_{r\,m[q]}\,,
    \qquad
    B_{m[q+1]}=\cF_{m[q+1]}\,,
\end{align}
which we refer to as its electric and magnetic components, respectively. In the following, we shall focus on the electric component, whose near-brane behavior provides the bulk field responsible for inducing a current on the worldvolume.

For simplicity, we impose Dirichlet boundary conditions, under which the leading boundary data of the field strength $\cF(\omega)$ vanish at $r=0$. The induced current is then identified with the coefficient of the subleading electric component,\footnote{For example, consider a Fronsdal field in AdS$_{d+1}$. In Poincaré coordinates and with frame (rather than spacetime) indices, its asymptotic expansion takes the form $\varphi_{a(s)}\sim z^{2-s}\varphi_{a(s)}^{(0)}+\dots+z^{d+s-2}J_{a(s)}+\dots$. The magnetic components of the higher-spin Weyl tensor are determined by the source $\varphi_{a(s)}^{(0)}$ and its derivatives, all of which vanish under Dirichlet boundary conditions. The magnetic contribution is therefore switched off, and the electric components probe the subleading response encoded in $J_{a(s)}$.}
\begin{align}
    J_{m[q]}(x)
    :=\lim_{r\to 0}r^{-\Delta}E_{m[q]}(x,r)\,,
    \label{eq:Jdef}
\end{align}
where $\Delta$ is determined by the background and by the fall-off of the field near the boundary, and fiber indices are suppressed. (For an analogous discussion of 0-form symmetries in AdS/CFT see e.g.~\cite{Marolf:2006nd}.)

Once its form indices are pulled back to the brane, $J$ defines a $q$-form on
$\Sigma_{p+1}$, which can be nontrivial only for $q\leq p+1$. The induced brane
charge is obtained by integrating the Hodge dual of this current over a suitable
$(p+1-q)$-cycle $\cC\subset\Sigma_{p+1}$. We consider the phase-space-dependent charge
\begin{align}
    Q[\cC](P)=\int_{\cC}\ast_{\Sigma}J^{\Y}_q\circ\Y(P)\,.
\end{align}
Here, $\Y(P)$ denotes a monomial in the momentum modes with Young symmetry $\Y$, and $\circ$ denotes the contraction of fiber indices. Unlike the construction in \cite{Gelfond:2006be}, where the charge is defined with an arbitrary parameter $\eta$, our phase-space-inspired framework allows us to integrate out $P$ on the worldvolume $\Sigma$ and thereby obtain an effective numerical charge. To this end, we introduce a measure $d\mu(P)$ on the momentum-mode space, with the modes $P^{(n)}_a=E_a{}^\mu P^{(n)}_\mu$ integrated out according to a prescribed phase-space averaging. We thus define the effective charge as
\begin{align}
    Q_{\rm eff}[\cC]
    =
    \int_{\cC}
    \int d\mu(P)\,
    \ast_{\Sigma}J_q^{\Y}\circ\Y(P).
    \label{eq:Qeff}
\end{align}
In contrast to the unaveraged $Q[\cC](P)$, here $Q_{\rm eff}[\cC]$ is a numerical quantity, provided that the integral over momenta is well-defined. Its value depends on the choice of the phase-space measure and the corresponding physical conditions.

The above averaging prescription has an important consequence for the higher-spin charges. Namely, if the integrand contains an odd number of a given momentum mode $P^{(i)}$, the integral vanishes by symmetry. By contrast, if the integrand is even in all $P^{(i)}$, the corresponding moments reduce to the tangent target space metric $\eta_{ab}$. As $J^{\Y}$ should be traceless in each group of indices, one easily deduces that the prescribed averaging leaves non-vanishing contributions only for totally antisymmetric representations $\Y(1^p)$, corresponding to ordinary $p$-form gauge fields. Therefore, although higher-spin charges can be defined as functions of the pullback phase-space variables, no nontrivial effective higher-spin charges survive this Lorentz-invariant averaging prescription.

To show that the current defined above is conserved, we note that away from the brane, the Bianchi identity and the bulk equations of motion take the form $\nabla\cF=0$ and $\nabla\ast\cF=0$, respectively. These imply that the induced current~\eqref{eq:Jdef} is covariantly conserved on the worldvolume:
\begin{align}
    \nabla_{\Sigma}(\ast_{\Sigma}J)=0\,,
    \label{eq:Jcons}
\end{align}
where $\nabla_\Sigma$ denotes the pullback of the background Lorentz-covariant derivative. Provided that the averaging operation is compatible with this derivative, the effective current will obey the same conservation law. Specifically, the charge associated with it is topological in nature, under the condition that the integration cycles are homologous to one another and that no singularities or sources lie between them.
\section{A Notion of Non-Abelian Gerbe on Self-Dual Backgrounds}\label{sec:4}
A $p$-form gauge field carrying a Young symmetry $\Y$ can be defined globally in flat space without difficulty. Extending this construction to curved backgrounds, however, is more subtle. The main obstruction arises from the Lorentz-covariant derivative in the gauge transformation: its square acts nontrivially on the gauge parameter through the background curvature, preventing the higher-form curvature from transforming covariantly, even in the simplest non-matrix-valued case. In conventional higher gauge theory \cite{baez2005higher,Baez:2010ya}, this obstruction is addressed by fake-flatness constraints, which relate higher-form connections to lower-degree data at the expense of their independence and dynamics. Alternatively, tensor hierarchies (see e.g. \cite{deWit:2008ta}) allow for more general non-abelian gauge transformations involving field strengths of different degrees acting as pseudo connections. 

These approaches motivate us to seek a formulation in which higher-form connections are independent off-shell fields with consistent finite gauge transformations. We achieve this by restricting the background to the self-dual sector and constraining fields to transform in the chiral representation of the Spin group. This approach can overcome the obstacle related to curvature in four dimensions, although its extension to higher dimensions remains an open question.


\subsection{Curvature obstruction to higher-form field strengths}

Unlike an ordinary gauge field, the gauge parameter of a higher-form gauge field can itself undergo gauge transformations, leading to a hierarchy of gauge-for-gauge symmetries~\cite{baez2005higher}. This hierarchy is captured by gerbes, which generalize principal bundles by allowing gauge transformations between gauge transformations; see Appendix~\ref{app:gerbes} for a short review. By analogy with one-form connections, one might expect that a non-abelian gerbe whose higher-form connection remains an independent field can be defined with a few minor modifications. This turns out not to be so simple: consistency typically forces one to link fields of different form degrees together \cite{deWit:2008ta}.

The above difficulty lies in the fact that a higher-form gauge field cannot in general be assigned an independent gauge transformation, because its field strength fails to be covariant. To see why, recall that an ordinary connection on a principal $G$-bundle $P\to M$ is locally described by one-forms $A_i\in\Omega^1(U_i,\mathfrak{g})$ on a good cover $\{U_i\}$ of $M$, related on double intersections $U_{ij}=U_i\cap U_j$ by
\begin{align}
    A_i=t_{ij}^{-1}A_j\,t_{ij}+t_{ij}^{-1}d\, t_{ij}\,.
\end{align}
Its finite gauge transformations are described by maps $g_i:U_i\to G$ satisfying $g_it_{ij}=t_{ij}g_j$, under which
\begin{align}\label{finite transform A}
    A\mapsto A'=g^{-1}Ag+g^{-1}dg\,,
    \qquad g\in G\,.
\end{align}
By analogy, one might expect a higher-form gauge field $\omega_p$ valued in the adjoint to transform as
\begin{align}\label{naive transform}
    \omega_p'=g^{-1}\omega_pg+D'\xi_{p-1}'\,,
    \qquad
    \xi'_{p-1}\in\Omega^{p-1}(M)\otimes\mathfrak g\,,
\end{align}
where $D'=d+[A',\cdot\,]$ is the covariant derivative associated with the transformed connection. However, the corresponding higher curvature does not, in general, transform covariantly:
\begin{align}
    \cF'(\omega_p'):=D'\omega_p'
    =g^{-1}\cF(\omega_p)g+g^{-1}[F_A,\xi_{p-1}]g\,.
\end{align}
Here, the additional term arises from the curvature obstruction $(D)^2\xi_{p-1}=[F_A,\xi_{p-1}]$. Thus, the naive transformation law \eqref{naive transform} does not preserve the covariance of the field strength. One way out is to introduce additional field strengths and modify the gauge transformation, so as to form a consistent hierarchy of differential forms. If, however, $\omega_p$ is to remain an independent off-shell field, the curvature obstruction must instead be eliminated by imposing suitable conditions on the geometry and on the representations carried by the fields.

\paragraph{Formal solutions.} The simplest way to eliminate the obstruction is to require the background connection to be flat, although this is a rather strong restriction. For a generic symplectic background, this can be achieved by associating a Weyl-algebra bundle to $M_d$ and consequently constructing a flat connection $\cD$, i.e.\ $\cD^2=0$~\cite{Fedosov:1994zz}. The price to pay is that the $p$-forms realized as flat sections of $\cD$ must be infinite-dimensional.

A more general solution, accommodating fields of different form degrees, is provided by a $\cQ$-manifold: a graded manifold endowed with a nilpotent degree-one vector field $\cQ$~\cite{Alexandrov:1995kv}. Locally, this structure gives rise to an $L_\infty$-algebra, whose cyclic extension admits a formal Maurer--Cartan action once a compatible graded symplectic structure is introduced. By assigning appropriate total degrees to the differential forms and auxiliary graded variables, one can organize all fields into a single graded object. This provides a natural top-down framework for incorporating tensor hierarchies and their associated flatness conditions.

We shall not pursue these formal approaches here and leave them for future work.

\subsection{Self-dual background and chiral representations}\label{sec:SD gerbes}

To remain within the usual spacetime setting, without enlarging the space of fields as in the approaches above, we seek a milder condition under which $\omega_p$ transforms consistently according to \eqref{naive transform}, so that non-abelian gerbes can be defined globally. We find that this is possible on $4d$ Ricci-flat self-dual backgrounds of split signature, provided the fields transform in chiral representations $\mathrm{Sym}^n(\mathbf 2)$ of $SL(2,\mathbb R)_L\subset Spin(2,2)$, with $\mathbf 2$ denoting the fundamental representation. The key is to implement the condition $[F_A,\xi]=0$ through self-duality. On a Ricci-flat background, self-duality can be expressed as the vanishing of one chiral component of the background Weyl tensor. Exact higher-spin solutions on such backgrounds can be found in e.g.~\cite{Tran:2025yzd,Misuna:2026has}.

We take the gauge fields $\omega_p$ and their gauge parameters $\xi_{p-1}$ to transform in the chiral representations. We write
\begin{align}
    \omega_{\boldsymbol{p}}^{\mathrm{Sym}^n(\mathbf 2)}(x,y)=\omega_{\boldsymbol{p}}^{\alpha(n)}\,y_{\alpha(n)}\,,\qquad
    \xi_{\boldsymbol{p-1}}^{\mathrm{Sym}^n(\mathbf 2)}=\xi_{\boldsymbol{p-1}}^{\alpha(n)}\,y_{\alpha(n)}\,,
\end{align}
where $y^\alpha$ are $SL(2,\mathbb R)_L$ spinors ($z^{\alpha}$ will be the $SL(2,\mathbb R)_R$-counterparts). These spinors descend from the null coordinates $P_\mu$ in the present setting. The curvature obstruction then takes the form
\begin{align}
    [F_A,\xi_{p-1}]
    =\rho(\mathcal R^{\mathrm{SD}})\xi_{p-1}=\cR^{\alpha}{}_{\beta}\,\xi_{p-1}^{\beta\,\alpha(n-1)}\,,
\end{align}
where $\mathcal R^{\mathrm{SD}}$ is the self-dual (SD) component of the Ricci-flat background curvature, which is simply the SD component of the Weyl tensor. Restricting the background geometry to $\mathcal R^{\mathrm{SD}}=0$ eliminates this obstruction,\footnote{this condition is different from fake-flatness conditions encountered in higher gauge theory cf. \cite{baez2005higher},} ensuring the consistency of the higher-form gauge transformations. Note that $\rho(\mathcal R^{\mathrm{SD}})=0$ constrains only the background geometry and does not impose any relation between $\omega_{\boldsymbol p}$ and the lower-degree fields. Consequently, $\omega_{\boldsymbol p}$ can remain as an independent off-shell field. See Appendix \ref{app:chiral} for details.

\paragraph{What about six dimensions?}
Given the simplicity of the four-dimensional case, one might expect a similar curvature constraint to work in six-dimensional Lorentzian spacetime,\footnote{Note that, in six dimensions, the Hodge star satisfies $\ast^2=+1$ when acting on 3-forms.} where $\mathrm{Spin}(5,1)\simeq SU^*(4)$ (see \cite{Basile:2024raj}). This is, however, not the case. 

In contrast to four dimensions, the background curvature $\cR_{AB}{}^{CD}$ does not decompose into independent chiral sectors, since the fundamental and antifundamental representations of $SU^*(4)$ are not associated with independent factors of the Spin group. Choosing gauge fields in representations carrying only fundamental or only antifundamental $SU^*(4)$ indices therefore does not eliminate the obstruction. In generic dimensions the only universally available choice within our construction is to take $\omega_p$ in the trivial Lorentz representation, so that the curvature acts trivially on it; see Appendix \ref{app:chiral}. Thus, while our approach yields non-abelian gerbes in four dimensions, we could not find a direct extension to higher dimensions within the present framework.

\paragraph{Higher-spin charges.}
With $\omega_p$ now globally well-defined, we define the effective higher-spin charge in the Ricci-flat SD setting by integrating over the auxiliary spinor variables:
\begin{align}
    Q_{\rm eff}
    =
    \int d\mu(y)\int_{\Sigma_{3-p}}
    \ast J_{\boldsymbol{p+1}}^{\alpha(2s-2)}
    \,y_{\alpha(2s-2)}\,,
    \qquad
    y_{\alpha(2s-2)}:=y_{\alpha_1}\cdots y_{\alpha_{2s-2}}\,.
\end{align}
Here, $d\mu(y)$ denotes the prescribed integration measure on the auxiliary spinor space. As in the previous case, we find that the effective higher-spin charges vanish after averaging. Thus, although higher-spin gauge fields admit nontrivial phase-space-dependent charges, they do not induce non-vanishing net charges on the branes under the prescribed averaging. Since the charged defects have dimensions at most three, we restrict $p$ to $p\leq 3$. In particular, $p=3$ corresponds to a point defect, for which the associated charge is a local operator. The same construction may also extend to massive higher-spin fields, provided they admit a formulation in terms of chiral representations.\footnote{See e.g. \cite{Zinoviev:2026osh} and references therein for recent developments in this direction.}

\section{Symmetry operators and their algebra}\label{sec:5}

This section generalizes some familiar extended operators to their higher-spin counterparts. To do so, we will first define certain objects within an abelian context, and subsequently extend the discussion to their higher-spin analogues. Some previous works on higher-form symmetries in gravity that are closely related to our study include \cite{Benedetti:2021lxj,Cheung:2024ypq,Hull:2024bcl}.

\subsection{Topological operator algebra}
In what follows, it will be useful to keep in mind the higher-form and higher-spin generalizations of Maxwell's equations,
\begin{subequations}\label{Maxwell eqs}
    \begin{align}
        \nabla\, \cF(\omega) &= \ast J_m, \\
        \nabla \ast \cF(\omega) &= \ast J_e,
    \end{align}
\end{subequations}
where the subscripts $m$ and $e$ denote magnetic and electric sources, respectively. When the gauge potential $\omega_{\boldsymbol{p}\geq 1}$ is globally defined, the first equation reduces to the Bianchi identity $\nabla\cF(\omega)=0$. Conversely, a nonvanishing magnetic current $J_m$ signals an obstruction to defining the gauge potential globally, as in the presence of magnetic monopoles.

Our analysis shares many features with the standard treatment of generalized global symmetries (see e.g. the lecture notes \cite{Bhardwaj:2023kri}). However, additional features arise when the fiber coordinates become non-commutative through the introduction of a $\star$-product. These can be counted as the higher-spin extensions of the usual higher-form symmetry structure. Also, even though much of the discussion below applies in general spacetime dimension $d$, we will specialize to $d=4$ when needed. In that case, we replace the dependence on $f(P)$ by $f(y)$, where $y^\alpha$ denotes an $SL(2,\mathbb{R})_L$ spinor. Throughout this subsection, we focus on the differential gauge symmetries and set aside the algebraic shift symmetries, which serve to gauge away the auxiliary components of the frame-like fields.

\paragraph{Topological operators.} We first consider Wilson-like operators. When a $(p-1)$-brane is charged under a $p$-form gauge field, the corresponding Wilson operator is
\begin{align}\label{Wilson}
    W_{q_e}[\Sigma_p]
    =\exp\Big[i\,q_e\oint_{\Sigma_p}\omega^{\Y}_p\circ \Y(P)\Big]\,,
\end{align}
where $\Sigma_p$ is a closed oriented $p$-cycle. For $p=1$, this reduces to the ordinary Wilson line associated with a charged particle. The operator depends explicitly on the auxiliary phase-space variables $P_a$, and we assume that $[P_a,P_b]=0$. In this case, there is no canonical notion of a representation trace $\tr_{\cR}$ associated with the representation $\cR$ carried by $\omega_p$.

To characterize the electric charge enclosed by the Wilson operator, we consider a $(d-p)$-dimensional ball $B_{d-p}$ transverse to the worldvolume of the charged $(p-1)$-brane, such that its boundary $S'_{d-p-1}=\partial B_{d-p}$ links the brane. The corresponding higher-spin electric charge is given by
\begin{align}
    Q_e(P)=\int_{B_{d-p}}\ast J_{\boldsymbol{p}}^{\Y}\circ\Y(P)\,.
\end{align}
The effective counterpart of $Q_e(P)$ is obtained by averaging over the auxiliary phase-space variables:
\begin{align}
    Q_e^{\rm eff}
    =\int d\mu(P)\int_{B_{d-p}}
    \ast J_{\boldsymbol{p}}^{\Y}\circ\Y(P)\,.
\end{align}
Using the generalized Maxwell equation, these expressions can equivalently be written in terms of the field strength as
\begin{align}
    Q_e(P)
    &=\int_{B_{d-p}}\nabla\ast\cF(\omega)\circ\Y(P)
    =\oint_{S'_{d-p-1}}\ast\cF(\omega)\circ\Y(P)\,,\\
    Q_e^{\rm eff}
    &=\int d\mu(P)\int_{B_{d-p}}
    \nabla\ast\cF(\omega)\circ\Y(P)
    =\int d\mu(P)\oint_{S'_{d-p-1}}
    \ast\cF(\omega)\circ\Y(P)\,.
\end{align}
Here, $\ast J_e$ is supported on the charged objects. Consequently, the electric charge depends on the integration cycle $S'_{d-p-1}$ only through its homology class, provided that the cycle is deformed without crossing other sources.

Similarly, the magnetic charge is defined by the flux through a closed $(p+1)$-cycle $S_{p+1}$ linking the magnetic defect:
\begin{align}
    Q_m(P)=\oint_{S_{p+1}}\cF(\omega)\circ\Y(P)\,.
\end{align}
If $\omega_p$ were globally defined in a neighbourhood of $S_{p+1}$, Stokes' theorem would imply $Q_m(P)=0$. Thus, a nonvanishing magnetic charge signals an obstruction to defining $\omega_p$ globally. To make this explicit, we cover $S_{p+1}$ by two patches $S_+$ and $S_-$, with common boundary $S'_p$. On each patch, the field strength is locally exact, $\cF=\nabla\omega^\pm_p$. We then obtain
\begin{align}
    Q_m(P)
    =\oint_{S'_p}
    \big(\omega^+_p-\omega^-_p\big)\circ\Y(P)\,,
\end{align}
where the orientation of $S'_p$ is chosen consistently with the boundaries of the two patches. Thus, the magnetic charge is determined by the transition data between the local gauge potentials on the overlap.

To elaborate the above, let us consider the example where 
$p=1$ in $d=4$. The magnetic defect is the worldline of a static monopole; at
fixed time, it is a point, which we surround by a sphere $S^2$. Cover $S^2$ by
the northern and southern patches $\Sigma_\pm=\{\theta\lessgtr\pi/2\}$, with
the equator $\Sigma'_1=S^1$ as their common boundary,
$\partial\Sigma_\pm=\pm S^1$. For spin one, the Dirac monopole of strength $g$
is described by
\begin{align}
    A^\pm=\tfrac{g}{2}\,(\pm1-\cos\theta)\,d\phi\,,\qquad
    F(A)=dA^\pm=\tfrac{g}{2}\,\sin\theta\,d\theta\wedge d\phi\,,
\end{align}
where $A^\pm$ is regular on $\Sigma_\pm$, with its Dirac string lying along
the opposite pole. On the overlap, the two potentials differ by a large gauge
transformation, $A^+-A^-=g\,d\phi=d\xi$. Hence
\begin{align}
    Q_m=\oint_{S^2}F=\oint_{S^1}\big(A^+-A^-\big)=2\pi g\,.
\end{align}
For higher-spin case, we can consider the one-form
$\omega^{\pm\,a(s-1)}=A^\pm\,V^a\cdots V^a$, defined in a rather restrictive
setting where $V^2=0$ and $\nabla V=0$. Under these conditions,
$\cF(\omega)\circ\Y(P)=F(A)\,(V\cdot P)^{s-1}$, and
\begin{align}
    Q_m(P)&=\oint_{S^1}\big(\omega^+-\omega^-\big)\circ\Y(P)
    =2\pi g\,(V\cdot P)^{s-1}\,,\\
    Q_m^{\rm eff}&=\int d\mu(P) \,Q_m(P)=0\,,\qquad\qquad s\geq 2\,.
\end{align}
The transition data is the large gauge parameter
$\xi^{a(s-1)}=g\,\phi\,V^a\cdots V^a$, whose winding along the equator
produces the flux. Note that, whenever $\cF$ admits a Hodge dual, we can similarly define the electric charge by $Q_e=\int_{S^2}\ast\cF$. If, in addition, the dual curvature is locally exact on each patch, $\ast\cF=d\widetilde\omega^\pm$, we can introduce dual potentials $\widetilde\omega^\pm$ and repeat the same patch construction as for the magnetic charge.

The above construction suggests the notion of magnetic defect associated with the 't Hooft operator. The 't Hooft operator, denoted by $T_{q_m}(\Sigma_{d-p-2})$, is the magnetic counterpart of the Wilson operator. It is a disorder operator characterized by a magnetic charge $q_m$ localized along $\Sigma_{d-p-2}$. In contrast to the Wilson operator, which is defined directly in terms of the gauge potential, the 't Hooft operator is defined through a singular boundary condition on the gauge field around its support, as illustrated by the magnetic monopole above. When a dual gauge potential $\widetilde\omega_{d-p-2}$ associated with $\omega_p$ can be introduced locally through electric-magnetic duality, one may formally express the 't Hooft operator in a Wilson-like representation as
\begin{align}\label{dual Wilson}
    T_{q_m}(\Sigma_{d-p-2})
    \sim \exp\Big[i\,q_m\oint_{\Sigma_{d-p-2}}
    \widetilde\omega_{d-p-2}\circ \Y(P)\Big]\,.
\end{align}
This expression should be regarded as a local representation of the disorder operator rather than its intrinsic definition. 

In the above example with $d=4$ and $p=1$, we can think of $W_{q_e}(\Sigma_1)$ as a Wilson loop supported on the equator $S^1$ of the sphere surrounding the monopole, while $T_{q_m}(\Sigma_1)$ is supported on the monopole worldline passing through the center of the sphere. The latter is not the same with the Dirac string which is a gauge artifact rather than the physical support of the 't Hooft operator.

\paragraph{Symmetry operators and non-commutativity.} Exponentiating the electric charge, we obtain the symmetry operator
\begin{align}
    U_{q_e}(\Sigma'_{d-p-1})=e^{i\,q_e\, Q_e}\,,
\end{align}
which can act naturally on the Wilson operator \eqref{Wilson}. Similarly, by exponentiating the magnetic charge, we get the following operator
\begin{align}
    U_{q_m}(\Sigma'_{p+1})=e^{i\,q_m\, Q_m}\,,
\end{align}
that can act on the 't Hooft operator. 

A distinguishing feature in our construction for higher-form symmetries is that the symmetry operators on $4d$ SD background can inherit a non-commutative product from the underlying higher-spin algebra. In particular, operators of the same type, whether electric or magnetic, need not commute under the star product:
\begin{align}
    U_{q_1}\star U_{q_2}
    \neq U_{q_2}\star U_{q_1},
    \qquad
    f\star g
    =
    f(y)\exp\left(
    i\,\epsilon^{\alpha\beta}
    \overleftarrow{\partial}_{\alpha}^{y}
    \overrightarrow{\partial}_{\beta}^{y}
    \right)g(y)\,.
\end{align}
Consequently, the composition of symmetry operators may depend on the order in which they are applied, leading to a non-commutative algebra of symmetry operators. That is, even though topological operators with codimension greater than or equal to two can be continuously deformed to pass through one another—provided that these deformations do not intersect the locations of the operators themselves—such commutativity in spacetime does not guarantee commutativity for higher-spin representatives when $\star$-product is applied.

\paragraph{Linking number.}
Extended operators can have nontrivial linking configurations, which play an important role in the algebra of extended observables. In spacetime, the relevant pair consists of a symmetry operator, supported on $\Sigma_{d-p-1}$, and the Wilson operator, supported on $\Sigma_p$. Their dimensions add up to $d-1$.

More generally, let $\Sigma_a,\Sigma_b\subset M_d$ be disjoint, closed, oriented submanifolds satisfying $\dim\Sigma_a+\dim\Sigma_b=d-1$. Choosing a chain $B_a$ such that $\partial B_a=\Sigma_a$, we define the linking number between $\Sigma_a$ and $\Sigma_b$ by
\begin{align}\label{Link def}
    {\rm Link}(\Sigma_a,\Sigma_b)
    :=\#(B_a\cap\Sigma_b)
    =\int_{M_d}\delta_{B_a}\wedge\delta_{\Sigma_b}\,.
\end{align}
Here, $\#(B_a\cap\Sigma_b)$ denotes the oriented intersection number, and $\delta_{B_a}$ and $\delta_{\Sigma_b}$ are the Poincaré-dual currents defined analogously to \eqref{Poincare delta}. The linking number is independent of the choice of $B_a$ provided that the intersection number of $\Sigma_b$ with every closed $(\dim\Sigma_a+1)$-cycle in $M_d$ vanishes.

Writing $U_\alpha(\Sigma_{d-p-1}):=\exp[i\,\alpha\,Q_e(\Sigma_{d-p-1})]$ for the symmetry operator, its action on the Wilson operator $W_{q_e}(\Sigma_p)$ is determined by the intersection of a chain bounded by $\Sigma_{d-p-1}$ with $\Sigma_p$:
\begin{align}
    U_\alpha(\Sigma_{d-p-1})\,W_{q_e}(\Sigma_p)
    =e^{i\,\alpha\,q_e\,{\rm Link}(\Sigma_{d-p-1},\Sigma_p)}
    W_{q_e}(\Sigma_p)\,U_{\alpha}(\Sigma_{d-p-1})\,.
\end{align}
The linking number remains invariant under deformations of either operator that do not involve crossing other insertion. It is purely geometric and globally topological, and so introducing the $\star$-product between $U_{\alpha}$ and $W_{q_e}$ does not alter the linking number or the corresponding geometric phase. Instead, it modifies the composition of operators defined via the $\star$-product. 
 
  \paragraph{Equal-time algebra.}
On an equal-time slice of dimension $d-1$, the relevant linking pair consists of $(\Sigma_p,\Sigma_{d-p-2})$, whose dimensions add up to $d-2$. Unlike the spacetime linking discussed above, this linking number characterizes the equal-time commutation relations between electric and magnetic operators.

At equal time, the Wilson and 't Hooft operators are supported on $\Sigma_p$ and $\Sigma_{d-p-2}$, respectively, within the spatial slice. Their algebra takes the form
\begin{align}\label{tHooft algebra}
    T_{q_m}(\Sigma_{d-p-2})\,W_{q_e}(\Sigma_p)\,
    T^{-1}_{q_m}(\Sigma_{d-p-2})
    =e^{\,2\pi i\,q_e\,q_m\,{\rm Link}(\Sigma_p,\Sigma_{d-p-2})}
    W_{q_e}(\Sigma_p)\,,
\end{align}
where the linking number is computed within the spatial slice. It is a global topological invariant of the two supports and is insensitive to the non-commutativity of the higher-spin algebra. 

In the monopole example discussed above where the Wilson loop can be taken along the equator $S^1$ of a sphere surrounding the monopole, and the 't Hooft operator is supported on the monopole worldline passing through the center of the sphere. At equal time, the monopole worldline intersects the spatial slice at a point, and the linking number is nontrivial when this point lies inside a surface bounded by the Wilson loop. The equator thus provides a  realization of the linking configuration, while the sphere surrounding the monopole serves as the surface used to measure its magnetic flux. For $p=2$, the same algebra instead relates a Wilson surface to a local magnetic disorder operator.
\subsection{Electric and magnetic generalized symmetries}
Using higher-form symmetries, one can explore an intriguing feature of electric-magnetic duality, in which the electric and magnetic charges also play relevant roles \cite{Gaiotto:2014kfa}. To illustrate this, let us consider an abelian Wilson operator $W_{q_e}[\Sigma_p]=e^{i\,q_e\,\int_{\Sigma_p}\omega_p}$ associated with a closed $p$-cycle. 
Under a shift of the gauge potential,
\begin{align}
    \omega_p\rightarrow\omega_p+\lambda_p,
    \qquad d\lambda_p=0,
\end{align}
the Wilson operator transforms as
\begin{align}
    W_{q_e}[\Sigma_p]\longrightarrow
    \exp\left(i\,q_e\int_{\Sigma_p}\lambda_p\right)
    W_{q_e}[\Sigma_p].
\end{align}
Observe that the shift acts on the Wilson operator by a phase. For this transformation to leave the Wilson operator invariant, we require $q_e\int_{\Sigma_p}\lambda_p\in 2\pi\Z$. In a more loose sense, we say $\frac{q_e}{2\pi}[\lambda_p]$ defines an integral cohomology class in $H^p(M_d,\mathbb Z)$, provided that the shift is flat and its holonomy gives trivial phases to $W_{q_e}(\Sigma_p)$. 

To make the discussion more systematic, recall that the Pontryagin dual of an abelian group $\Gamma$ is $ \widehat{\Gamma}
    ={\rm Hom}(\Gamma,U(1))$, whose elements assign phases to the elements of $\Gamma$. For a pure gauge theory with connected gauge group $G$, the electric $p$-form symmetry is associated with the center
\begin{align}
    Z(G)=\{z\in G\mid zg=gz,\ \forall g\in G\}\,,
\end{align}
because $z$ acts on $W_{q_e}$ by a phase. The corresponding electric charges, on the other hand, belong to the Pontryagin dual group $\widehat{Z(G)}={\rm Hom}(Z(G),U(1))$. They correspond to the phase by which $z$ acts on $W$. Note that we have not included higher-spin effects in the discussion.

On the magnetic side, a magnetic defect $T_{q_m}(\Sigma_{d-p-2})$ is linked by a sphere $S^{p+1}$, and its magnetic charge is the topological class of the gauge bundle restricted to this sphere. In what follows, we take $p=1$ and the corresponding magnetic $(d-3)$-form symmetry group is therefore the Pontryagin dual
$\widehat{\pi_1(G)}={\rm Hom}(\pi_1(G),U(1))$. The electric--magnetic correspondence can be summarized as follows

\begin{align}\label{E-M dictionary}
    \renewcommand{\arraystretch}{1.4}
    \begin{array}{c|c|c}
    \text{\ \ Sector\ \ }&\text{\ \ Symmetry group\ \ }&\text{\ \ Charge group\ \ }\\ \hline\hline
    \text{Electric\ } (p=1) &Z(G)&\widehat{Z(G)}\\
    \text{Magnetic\ }(p=1) &\widehat{\pi_1(G)}&\pi_1(G)\\\hline
    \end{array}
\end{align}
With the charge groups identified, we now turn to a higher-spin extension on a $4d$ self-dual Ricci-flat background of split signature, in which fields transform in chiral representations of $SL(2,\mathbb R)_L\subset{\rm Spin}(2,2)\simeq SL(2,\mathbb R)_L\times SL(2,\mathbb R)_R$. To see how higher spins enter, consider the principal embedding $SL(2,\mathbb R)_L\hookrightarrow SL(n,\mathbb R)$. In what follows, we take the gauge field to be a dynamical $\mathfrak{sl}(n,\mathbb R)$-valued one-form connection, whose components $\omega^{\alpha(2s-2)}$ arise from this embedding, so that the dictionary~\eqref{E-M dictionary} applies with $p=1$.

Under this embedding, the fundamental representation $\mathbf n$ becomes the irrep $\mathrm{Sym}^{n-1}(\mathbf 2)$ of $SL(2,\mathbb R)_L$, with spin $j=\frac{n-1}{2}$, while $\mathbf n\otimes\mathbf {\bar n}$ decomposes as
\begin{align}
    \mathfrak{gl}(n,\mathbb R)\simeq\bigoplus_{s=1}^{n}\mathrm{Sym}^{2s-2}(\mathbf 2)\,,
    \qquad
    \mathfrak{sl}(n,\mathbb R)\simeq\bigoplus_{s=2}^{n}\mathrm{Sym}^{2s-2}(\mathbf 2)\,,
\end{align}
that is, into fields $\omega^{\alpha(2s-2)}$ of spin $s=1,\dots,n$, consistent with $\sum_{s=1}^{n}(2s-1)=n^2$. The spin-1 component $\mathrm{Sym}^0(\mathbf 2)$ is the trace, which is removed by the traceless condition, leaving spins $s=2,\dots,n$ in $\mathfrak{sl}(n,\mathbb R)$. Applying the dictionary~\eqref{E-M dictionary}, we find\footnote{See, e.g.,~\cite{nakahara2018geometry} for the relevant topological facts.}
\begin{align}
    Z(SL(n,\mathbb R))=
    \begin{cases}
        \mathbb Z_2\,, & n\ \text{even}\,,\\
        1\,, & n\ \text{odd}\,,
    \end{cases}
    \qquad
    \pi_1(SL(n,\mathbb R))=\pi_1(SO(n))\,.
\end{align}
For even $n$, the center of $SL(n,\mathbb R)$ is generated by the image of $-1\in SL(2,\mathbb R)_L$, i.e., the fermion parity $(-1)^F$. It acts as $-1$ on irreps carrying half-integer spin, such as the fundamental $\mathrm{Sym}^{n-1}(\mathbf 2)$, and trivially on the integer-spin components $\omega^{\alpha(2s-2)}$ of the connection. It therefore defines an electric 1-form symmetry acting on Wilson lines in the fundamental representation. For odd $n$, the center is trivial.

On the magnetic side, the dictionary~\eqref{E-M dictionary} with $p=1$ gives the symmetry group $\widehat{\pi_1}(SO(n))$, with
\begin{align}
    \pi_1(SO(n))=
    \begin{cases}
        \mathbb Z\,, & n=2\,,\\
        \mathbb Z_2\,, & n\geq3\,.
    \end{cases}
\end{align}
The corresponding magnetic symmetry groups follow from $\widehat{\mathbb Z}=U(1)$ and $\widehat{\mathbb Z}_2=\mathbb Z_2$: the symmetry is $U(1)$ for $n=2$ (the gravity case) and $\mathbb Z_2$ for $n\geq3$. For $\omega_2$ in four dimensions, the magnetic charge
\begin{align}
    Q_m(y)=\oint_{\Sigma_3}\cF(\omega_2)=\oint_{\Sigma_3}\ast_4\, \nabla\tilde\omega_0\,,
\end{align}
where $\ast_4$ denotes the Hodge star on $M_4$, depends on $\Sigma_3$ only through its homology class in the complement of the magnetic defects. It generates a 0-form magnetic symmetry, which is $U(1)$ when $\omega_2$ has quantized fluxes. Notice that $Q_m$ also generates the shift symmetry $\tilde\omega_0\to\tilde\omega_0+c$ for the dual 0-form field.

\subsection{Defects and their algebra}

Symmetry defects can exhibit rich structures when they are coupled to other branes or when several defects are brought together. In particular, when a topological symmetry operator terminate on a brane, it may give rise to an endpoint operator whose algebra determined by the linking of cycles within the brane worldvolume. Such configurations provide a natural extension of the electric and magnetic defect algebra discussed above, allowing symmetry actions to be probed in the presence of defect networks. In this subsection we study the endpoint algebra, including configurations in which the endpoint itself terminates on a further defect. We then briefly discuss the braiding and fusion of extended operators, which describe their exchange and composition and can lead to non-invertible symmetry structures. We then consider Chern--Simons theory as a concrete setting in which these algebraic structures, including their higher-spin extensions, can be explored.

\paragraph{Endpoint algebra.} Let us consider the case where $\Sigma_p$ ends on another brane $\Sigma_q$, so that its boundary $C_{p-1}:=\partial\Sigma_p\subset\Sigma_q$ is a closed $(p-1)$-cycle on the worldvolume of $\Sigma_q$, with $p-1<q$. We denote by $\cV_\alpha(C_{p-1})$ the endpoint operator on which $U_\alpha(\Sigma_p)$ terminates. To probe its algebra, consider a topological operator $U_\beta(\Gamma_{q-p})$ of the worldvolume theory on $\Sigma_q$, supported on a closed cycle $\Gamma_{q-p}\subset\Sigma_q$ disjoint from $C_{p-1}$. Since $(p-1)+(q-p)=q-1$, the two supports can link within $\Sigma_q$, and deforming $U_\beta$ across the endpoint gives
\begin{align}
    U_\beta(\Gamma_{q-p})\,
    \cV_{\alpha}(C_{p-1})
    =
    e^{i\,\alpha\,\beta\,\mathrm{Link}_{\Sigma_q}(\Gamma_{q-p},\,C_{p-1})}\,
    \cV_{\alpha}(C_{p-1})\,
    U_\beta(\Gamma_{q-p})\,,
\end{align}
More generally, the endpoint locus need not be closed: $\Sigma_p$ may end on a chain $D_{p-1}\subset\Sigma_q$ whose boundary lies on a further defect $\Lambda\subset\Sigma_q$. In this case, $D_{p-1}$ defines a relative homology class $[D_{p-1}]\in H_{p-1}(\Sigma_q,\Lambda)$, which provides a natural setting for configurations in which the endpoint itself terminates on another defect.\footnote{See, e.g.,~\cite{Bhardwaj:2023kri} for examples.}

\paragraph{Braiding.}
Let us consider $n$ parallel topological line operators $\cL_i$, with $i=1,\ldots,n$, in a $2+1$-dimensional spacetime. Continuously exchanging their positions without allowing the lines to intersect generates the braid group $\cB_n$. Its elementary generators $\sigma_i$ exchange adjacent lines $\cL_i$ and $\cL_{i+1}$, with exchanges of disjoint pairs commuting, $\sigma_i\sigma_j=\sigma_j\sigma_i$ for $|i-j|\geq 2$. Unlike the permutation group, $\cB_n$ does not impose $\sigma_i^2=1$, since exchanging two lines twice need not be topologically equivalent to doing nothing.

In a gauge theory, such line operators can be realized by Wilson lines,
\begin{align}
    W_R(C)
    =\tr_R\,\cP
    \exp\left(i\oint_C\cA\right),
\end{align}
where $\cA=\cA^I\ttb_I$ is a matrix-valued gauge connection and $\cP$ denotes path ordering. For non-Abelian gauge theories, the exchange of two Wilson lines can act nontrivially on the tensor product of their representation spaces. Schematically, this action is described by a braiding operator $ B_{R_1R_2}$,
\begin{align}\label{brading}
    \mathbf W_{R_1}(C_1)\otimes
    \mathbf W_{R_2}(C_2)
    \rightarrow
    B_{R_1R_2}
    \left[
     \mathbf W_{R_2}(C_2)\otimes
    \mathbf W_{R_1}(C_1)
    \right],
\end{align}
where $\mathbf W_R(C)$ denotes the Wilson line before taking the trace. Closing the lines and taking the appropriate traces gives correlation functions that encode the braiding information. We keep this description formal, since an explicit realization of $ B_{R_1R_2}$ requires a specific quantum theory and choice of representations; see e.g. \cite{Witten:1988hf}.

\paragraph{Fusion and non-invertible symmetry.}
When two Wilson lines are brought together, they can fuse into a line in any of the allowed fusion channels,
\begin{align}
    W_{R_1}\times W_{R_2}
    =\sum_R \cF_{R_1R_2}{}^{R}W_R\,,
\end{align}
where $\cF_{R_1R_2}{}^{R}$ denotes the fusion multiplicities. In particular, the fusion of symmetry defects need not yield a unique invertible operator; it can instead produce a sum of distinct defects, as occurs for non-invertible symmetries. More generally, fusion can be described through the operator product expansion of extended operators; see e.g.~\cite{Albert:2026utu} and reference therein.

\paragraph{Chern--Simons example.}
The braiding and fusion structures of line operators depend on the underlying gauge algebra and its representations. In higher-spin gauge theories, the enlarged gauge algebra and the associated non-commutative fiber product may modify these structures. To explore this possibility, we consider a three-dimensional Chern--Simons (CS) theory arising as the boundary theory of a four-dimensional topological bulk theory.

Consider a gauge theory described by an $\mathfrak{so}(2,2)$-valued dynamical gauge field $\cA$ on a $4d$ SD spacetime of split signature. Its curvature is $\cF=d\cA+\cA\wedge\cA$, and we take the bulk action to be
\begin{align}
    S_{\rm bulk}
    =\frac{\kappa}{4\pi}\int_{M_4}\tr(\cF\wedge\cF)\,.
\end{align}
Since $\tr(\cF\wedge\cF)=d\,\mathrm{CS}_3(\cA)$, with
\begin{align}
    \mathrm{CS}_3(\cA)
    =\tr\left(
    \cA\wedge d\cA+\frac{2}{3}\cA\wedge\cA\wedge\cA
    \right),
\end{align}
the bulk action reduces to a Chern--Simons term on the boundary,
\begin{align}
    S_{\rm bulk}
    =\frac{\kappa}{4\pi}\int_{\partial M_4}\mathrm{CS}_3(\cA)\,,
\end{align}
whenever $\cA$ extends smoothly over $M_4$.\footnote{This is slightly different with the normalization convention in e.g. \cite{Closset:2012vp}. There, the authors work in Euclidean signature with compact groups, where the coefficient reads $i\kappa/4\pi$; for an abelian field, $\frac{i}{16\pi}\int d^4x\,\epsilon^{\mu\nu\rho\lambda}F_{\mu\nu}F_{\rho\lambda}=\frac{i}{4\pi}\int F\wedge F$. The factor of $i$ is absent in the present signature. Moreover, since $SL(2,\mathbb R)$ is non-compact with $\pi_3(SL(2,\mathbb R))=0$, the quantization of the coefficient that follows from large gauge transformations for compact groups such as $SU(2)$ does not apply here, and we treat $\kappa$ as a free parameter. }

In split signature, we have
$\mathfrak{so}(2,2)\simeq \mathfrak{sl}(2,\mathbb R)_L\oplus\mathfrak{sl}(2,\mathbb R)_R$,
allowing us to decompose the connection into two independent chiral sectors, $\cA=\cA_L+\cA_R$. In terms of two-component spinor indices, the generators decompose as
\begin{align}
    L^{ab}\mapsto
    \epsilon^{\alpha\beta}L^{\dot\alpha\dot\beta}
    +\epsilon^{\dot\alpha\dot\beta}L^{\alpha\beta}\,,\qquad
    L^{\alpha\beta}=L^{(\alpha\beta)}\,,\quad
    L^{\dot\alpha\dot\beta}=L^{(\dot\alpha\dot\beta)}\,.
\end{align}
Accordingly, the connection can be written as
$\cA_L=\omega^{\alpha\beta}L_{\alpha\beta}$ and
$\cA_R=\omega^{\dot\alpha\dot\beta}L_{\dot\alpha\dot\beta}$,
where $\omega^{\alpha\beta}$ and $\omega^{\dot\alpha\dot\beta}$ are the corresponding chiral connection one-forms. In the following, we focus on the left-handed sector and organize the fields in representations of $\mathfrak{sl}(2,\mathbb R)_L$. 
The bulk action then takes the form
\begin{align}\label{topological action 4d}
    S_{\rm bulk}^{\rm chiral}=\frac{\kappa}{4\pi}\int_{M_4}
    \langle \cF_L\wedge \cF_L\rangle_y\,,
\end{align}
where $\langle \,,\rangle_y$ denotes the inner product used to absorb the $y$-variables. This action is topological and does not affect the local bulk equations of motion. Using the principal embedding $SL(2,\mathbb R)_L\hookrightarrow SL(n,\mathbb R)$, we can extend the gauge algebra to $\mathfrak{sl}(n,\mathbb R)$, leading to an $\mathfrak{sl}(n,\mathbb R)$ Chern--Simons theory on the boundary.\footnote{See, e.g., \cite{Blencowe:1988gj,Pope:1989vj,Campoleoni:2010zq} for related studies. Unlike these works, our starting point is a $4d$ SD bulk theory rather than an AdS$_3$ theory.} Propagating bulk degrees of freedom can be included by adding a Yang--Mills-type kinetic term $\int\langle\cF_L\wedge\ast\cF_L\rangle_y$. In this case,~\eqref{topological action 4d} plays the role of a $\theta$-term: it leaves the local bulk equations of motion unchanged but contributes a Chern--Simons term on the boundary.

The defect operators of the boundary theory can now be described in terms of Wilson and 't Hooft lines. A Wilson line in a representation $R$ of $SL(n,\mathbb R)$ is given by
\begin{align}
    W_R(C)
    =\tr_R\,\cP\exp\left(i\oint_C\cA_L\right),
    \qquad C\subset\partial M_4\,.
\end{align}
These lines are the electric probes of the boundary gauge theory. Their exchange and fusion are governed by the braiding and fusion structures of the Chern--Simons theory. In particular, the braiding of two Wilson lines can act nontrivially on their combined representation space, while their fusion can decompose into several allowed channels.

The magnetic counterparts are disorder operators, or 't Hooft operators, supported at points in the three-dimensional boundary theory. They are defined by imposing a prescribed singularity of the gauge connection around the insertion, characterized by its holonomy along a small circle linking the point. Thus, Wilson lines and 't Hooft operators provide electric and magnetic probes of the boundary gauge theory, respectively. Their linking gives rise to a mutual algebra between the line and point operators. In the higher-spin theory, the relevant gauge algebra is enlarged to $\mathfrak{sl}(n,\mathbb R)$, and the resulting defect algebra may therefore probe the higher-spin structure of the boundary theory.

\section{Implications of higher-form symmetries}\label{sec:6}

Having illustrated how higher-spin symmetries may be incorporated into extended objects and operators, it is natural to ask what physical implications such a generalization may have. In this section, we explore several possible consequences, focusing on three related aspects: spontaneous symmetry breaking (SSB), correlation functions, and soft theorems. We first discuss how higher-spin extensions may enrich the structure of symmetry breaking and its associated low-energy excitations. We propose a scheme for computing correlation functions of extended operators, before turning our focus to soft theorems.

\subsection{Spontaneous symmetry breaking}

Let us first review spontaneous symmetry breaking (SSB) in the context of higher-form symmetries, a subject with a long history dating back to the seminal works~\cite{Polyakov:1975rs,Polyakov:1976fu,tHooft:1977nqb}. More recent developments, particularly concerning the higher-form generalization of Goldstone's theorem and its implications for low-energy effective theories, can be found in~\cite{Lake:2018dqm,Hofman:2018lfz,Delacretaz:2019brr,Iqbal:2021rkn}. 
Unlike the familiar $0$-form case, where SSB is characterized by the breaking of a global symmetry group $G$ down to a subgroup $H$, higher-form symmetry breaking is typically associated with degenerate ground states, much like the degenerate vacua of a Higgs field. The distinction is that these ground states cannot generally be distinguished by local order parameters. Instead, their different realizations are detected by the expectation values of extended operators. In this subsection, we focus on Wilson operators, which are generally less singular than their 't Hooft counterparts.

The phases of a continuous $p$-form symmetry can be diagnosed by the large-volume behaviour of the Wilson operator expectation value $\langle W_{q_e}(\Sigma_p)\rangle$. In an unbroken, confining phase, the expectation value exhibits a generalized area law,
\begin{align}
    \big\langle W_{q_e}(\Sigma_p)\big\rangle
    \sim e^{-T\,{\rm Vol}_{p+1}(\Sigma_{p+1})}\,,
\end{align}
where $\partial\Sigma_{p+1}=\Sigma_p$ and $\Sigma_{p+1}$ is an extremized chain. In the broken phase, it instead exhibits a generalized perimeter law,
\begin{align}
    \big\langle W_{q_e}(\Sigma_p)\big\rangle
    \sim e^{-\mu\,{\rm Vol}_{p}(\Sigma_p)}\,.
\end{align}
Here $T$ is the generalized tension associated with the volume law, while $\mu$ is the coefficient governing the support-volume law.  

The spontaneous breaking of a continuous $p$-form symmetry gives rise to a massless $p$-form Goldstone field. To illustrate this schematically, let us modify the action \eqref{action 1 flat} by introducing a background two-form gauge field $B_{\boldsymbol 2}$, so that $S_1^{\rm flat}[h,\Omega]\to S_1^{\rm flat}[h,\Omega,B]$. The resulting action is obtained by replacing $dh$ with $dh-B_{\boldsymbol 2}$:
\begin{align}
    S^{\rm flat}_1[h,\Omega,B] = \int_{M_4}\Big((dh - B_{\boldsymbol 2})^{af(s-2)} - \tfrac12 \te_m\,\Omega^{af(s-2),m}\Big)\wedge \Omega^{b}{}_{f(s-2),}{}^{c}\; \mathcal E^{n_4}\,\epsilon_{abcn_4}\,.
\end{align}
This modification can be understood as coupling the Goldstone field to a background two-form gauge field. The action is invariant under the background gauge transformations
\begin{align}
    \delta B_{\boldsymbol 2}^{a(s-1)}=d\Lambda_{\boldsymbol 1}^{a(s-1)},\qquad
    \delta h^{a(s-1)}=\Lambda_{\boldsymbol 1}^{a(s-1)}\,,
\end{align}
which is a combination of a shift and differential symmetry. At vanishing background field, we recover the original action and the free propagation of the gauge field $h$. In the spontaneously broken phase, the vacuum is not invariant under the action of the one-form symmetry operator $U_\alpha(\Sigma_2)$. The resulting massless Goldstone mode is thus described by $h^{a(s-1)}$. 
In the weakly coupled regime, the expectation value of the Wilson operator can then be evaluated using the Gaussian approximation
\begin{align}
    \left\langle W_{q_e}(\Sigma_1)\right\rangle
    \simeq
    \exp\left[
    -\frac{q_e^2}{2}
    \oint_{\Sigma_{1;x}}\oint_{\Sigma_{1;y}}
    \left\langle h(x)h(y)\right\rangle
    \right],
\end{align}
where the contraction of fiber and form indices, as well as the integrations along the loop, are understood. Here, the perimeter-law contribution arises from the short-distance singularity of the propagator at coincident points along the loop. It gives $\log\langle W_{q_e}(\Sigma_1)\rangle\simeq-\mu\,\mathrm{Length}(\Sigma_1)$, with a non-universal coefficient $\mu\propto q_e^2/\epsilon$ that can be absorbed into a local counterterm. The remaining long-distance contribution comes from the massless Goldstone propagator, which falls off as $|x-y|^{-2}$ in four dimensions. The corresponding double contour integral is invariant under a uniform rescaling of the loop and can depend on its shape, but does not generate an area-law contribution.

\paragraph{Locality and the Coleman--Mermin--Wagner theorem.}

An important constraint on spontaneous symmetry breaking (SSB) of higher-form symmetries is a restriction on the spacetime dimensions in which it can occur. Under the usual assumptions of locality in a QFT, a continuous $p$-form global symmetry cannot be spontaneously broken in spacetime dimensions $d\leq p+2$~\cite{Gaiotto:2014kfa,Lake:2018dqm}, generalizing the Coleman--Mermin--Wagner (CMW) theorem~\cite{Mermin:1966fe,Coleman:1973ci}. In four spacetime dimensions, the two cases of interest are summarized in Table~\ref{tab:CMW}.

\begin{table}[ht!]
    \centering
    \begin{tabular}{c|c|c|c}
        Form degree of $\omega_p$ & $d$ vs.\ $p+2$ & SSB of electric symmetry & Charged objects \\ \hline\hline
        $p=1$ & $4>3$ & Allowed & Point particles \\
        $p=2$ & $4=4$ (marginal) & Forbidden & Strings \\ \hline
    \end{tabular}
    \caption{Spontaneous breaking of the electric $p$-form symmetry in $d=4$, as constrained by the generalized Coleman--Mermin--Wagner theorem.}
    \label{tab:CMW}
\end{table}

A one-form gauge field can support a phase with spontaneously broken electric $1$-form symmetry, where higher-spin modes play the role of Goldstone fields and Wilson operators obey a perimeter law. For $p=2$, by contrast, the symmetry remains unbroken. However, since $d=4$ is the marginal dimension, the absence of SSB does not by itself determine the precise scaling of the Wilson surface. Indeed, in the Gaussian approximation, the propagator of the two-form field decays as $|x-y|^{-2}$, so that, schematically and up to its tensor structure,
\begin{align}
    \langle W_q(\Sigma_2)\rangle
    &\simeq
    \exp\Bigg[-\frac{q^2}{2}
    \int_{\Sigma_2}\!\int_{\Sigma_2}
    \langle B(x)B(y)\rangle\Bigg]\simeq
    \exp\Bigg[-\frac{q^2}{2}
    \int_{\Sigma_2}\!\int_{\Sigma_2}
    \frac{d^2\sigma\,d^2\sigma'}{|x-x'|^2}\Bigg]\,.
\end{align}
For a surface of characteristic size $L$, the short-distance singularity of the propagator gives a logarithmic enhancement of the area-law contribution, yielding schematically
\begin{align}
    \langle W_q(\Sigma_2)\rangle
    \sim
    \exp\!\left[-c\,q^2\,\mathrm{Area}(\Sigma_2)
    \log\left(\frac{L}{\epsilon}\right)\right],
\end{align}
where $c$ is a numerical coefficient and $\epsilon$ is a UV cutoff. Again, the UV-divergent contribution proportional to $\mathrm{Area}(\Sigma_2)\log(1/\epsilon)$ can be absorbed into a local counterterm. The remaining scale dependence, involving $\mathrm{Area}(\Sigma_2)\log(\mu L)$ after renormalization, suppresses the Wilson surface at large $L$. Thus, no nonzero large-surface order parameter survives, in agreement with the absence of spontaneous symmetry breaking.

Note that the above dimensional restriction relies on locality assumptions underlying CMW theorem. In theories with nonlocal kinetic operators, such as fractional powers or logarithmic functions of the d'Alembertian $\Box$ operator, the infrared behaviour of the massless fluctuations can be modified, and the usual dimensional bound need not apply.
\subsection{Correlation functions of well-separated Wilson operators}
We now outline a framework for computing correlation functions of non-local operators, which can probe aspects of a theory that are not readily captured by conventional scattering amplitudes. For simplicity, we focus on Wilson operators and regard their correlation functions as functionals of the embeddings $\Sigma_i\hookrightarrow M_d$.

To compute correlation functions of $W_{q_i}(\Sigma_i)$, we choose a reference point $r_i$ for each support $\Sigma_i$. It is then convenient to rewrite the Wilson operator using Stokes' theorem. Assuming that $\Sigma_i$ bounds a $(p+1)$-dimensional chain
$\mathcal C_i$, with $\partial\mathcal C_i=\Sigma_i$, Stokes'
theorem allows us to write
\begin{align}
    W_{q_i}(\Sigma_i)
    =\exp\Bigg[
    \frac{i \,q_i}{p!(p+1)}
    \int_{\mathcal C_i}d^{p+1}\sigma\,
    \{x_i^{\nu},x_i^{\mu_1},\dots,x_i^{\mu_p}\}
    \mathcal F_{\nu\mu_1\dots\mu_p}(r_i+x_i)
    \Bigg]\,.
\end{align}
Expanding the field strength around $r_i$ gives rise to a collection of geometric moments,
\begin{align}
    \mathcal V_i^{\nu\mu_1\dots\mu_p|\rho_1\dots\rho_n}
    :=\frac{1}{p!n!}\int_{\mathcal C_i}d^{p+1}\sigma\,
    \{x_i^{\nu},x_i^{\mu_1},\dots,x_i^{\mu_p}\}
    x_i^{\rho_1}\dots x_i^{\rho_n}\,,
\end{align}
which encode the geometry of the embedding. In terms of these moments, the Wilson operator admits a multipole expansion,
\begin{align}
    W_{q_i}(\Sigma_i(r_i))
    =\exp\Bigg[
    \frac{i\, q_i}{p+1}
    \sum_{n=0}^{\infty}
    \mathcal V_i^{\nu\mu_1\dots\mu_p|\rho_1\dots\rho_n}
    \partial_{\rho_1}\dots\partial_{\rho_n}
    \mathcal F_{\nu\mu_1\dots\mu_p}(r_i)
    \Bigg]\,.
\end{align}

The correlation functions can then be formally expressed in the first-quantized path-integral formulation, in terms of frame components, as
\begin{align}
    \Big\langle\prod_iW_{q_i}(\Sigma_i)\Big\rangle
    =\int \cD P_c\,\cD x^c\,\cD g_{ab}\,
    \prod_{i=1}^n W_{q_i}(\Sigma_i)\,
    e^{iS[x,P,g_{ab}]}\,,
\end{align}
where $W_{q_i}$ may be viewed as extended vertex operators built from $(x,P)$, possibly dressed with polarization vectors, with $P$ integrated over so that it drops out of the final expression.
Unlike string theory, however, the membrane theory does not admit a complete gauge fixing of the worldvolume metric $g_{ab}$, owing to the absence of worldvolume Weyl invariance. Nevertheless, the multipole expansion provides a perturbative prescription for treating non-local operator insertions: one can expand them in terms of geometric moments and local field strengths, and evaluate the resulting correlation functions order by order in the worldvolume path integral.

\subsection{No-Go Arguments and Soft Theorems from higher-form symmetries}

When studying higher-spin theories, one must confront several no-go theorems~\cite{Weinberg:1964ew,Coleman:1967ad}, which severely restrict the existence of nontrivial scattering amplitudes for massless fields of spin $s>2$; see~\cite{Bekaert:2010hw,Campoleoni:2017mbt} for discussions. These restrictions motivate us to look beyond the conventional $S$-matrix and explore other types of observables, as we have done above. From this perspective, it is natural to investigate soft theorems associated with spontaneously broken higher-form symmetries (see, e.g.~\cite{Afshar:2018apx,Berean-Dutcher:2025ohp}).

Let us first clarify which mode plays the role of the soft particle. In our setup, the $p$-form gauge field $\omega_p$ couples to the conserved current $J_p$ of a $(p-1)$-form global symmetry, under which $(p-1)$-dimensional objects are charged. When this symmetry is spontaneously broken, $\omega_p$ becomes a massless Goldstone mode. The Ward identity for $J_p$, together with the conservation of the momentum-space current associated with the charged extended object, constrains the emission of this mode and gives rise to a corresponding soft theorem. In the gapped phase, by contrast, no such massless Goldstone mode is present. The Ward identity then instead describes the action of the conserved symmetry charge on charged operators, without giving rise to a Goldstone soft-emission theorem.

\paragraph{Ward identity of single-type extended objects.} In what follows, we assume that $J_{\boldsymbol p}$ is a $p$-form conserved current, satisfying $\nabla \ast J_{\boldsymbol p}=0$. Let us consider correlation functions of the current $J_{\boldsymbol p}$ with compact, finite-size operators $\cO_i(\Sigma(x_i))$, centered at $x_i$ and charged under the $(p-1)$-form symmetry. Assuming that the supports of these operators are well separated, the Ward identity approximately takes the form
\begin{align}\label{Ward 1}
    &\nabla_{\mu}\Big\langle
    J^{\mu\nu[p-1]}(x)
    \cO_1(\Sigma(x_1))\dots
    \cO_n(\Sigma(x_n))
    \Big\rangle
    \nn\\
    &\qquad =
    \sum_{i=1}^n
    \delta_{\mathcal C_i}^{\nu[p-1]}(x-x_i)
    \Big\langle
    \cO_1(\Sigma(x_1))\dots
    \delta\cO_i(\Sigma(x_i))\dots
    \cO_n(\Sigma(x_n))
    \Big\rangle\,,
\end{align}
where the infinitesimal symmetry transformation of each operator is defined by
\begin{align}
    \delta\cO_i=[Q,\cO_i]\,,\qquad
    Q=\int_{\Sigma_{d-p}} *J_{\boldsymbol p}\,.
\end{align}
Here, $\delta_{\mathcal C_i}^{\nu[p-1]}$ is an antisymmetric delta distribution supported on the $(p-1)$-dimensional submanifold $\mathcal C_i$, given by
\begin{align}
    \delta_{\mathcal C}^{\nu[p-1]}(x)
    :=
    \int_{\mathcal C_{p-1}}
    dy^{\nu_1}\wedge\cdots\wedge dy^{\nu_{p-1}}\,
    \delta^{(d)}(x-y)\,.
\end{align}
To proceed, we transform the above Ward identity into momentum space. For this purpose, we work in flat spacetime and assume translation invariance, allowing us to write
\begin{subequations}
    \begin{align}
        J^{\mu[p]}(x)&=\int \frac{d^dk}{(2\pi)^d}e^{i\,k\cdot x}\,J^{\mu[p]}(k)\,,\\
        \cO_i(\Sigma(x_i))&=\int \frac{d^dp_i}{(2\pi)^d}e^{i\,p_i\cdot x_i}\,\cO_i(p_i)\,,
    \end{align}
\end{subequations}
where $p_i$ denotes the momentum of the non-local operator $\cO_i$. The Ward identity \eqref{Ward 1} reduces to
\begin{align}
    \sum_i p_{i\mu}G^{\mu\nu[p-1]}_{n+1}(k;p_1,\dots,p_n)
    =
    \sum_i \tg_i G^{\nu[p-1]}_n(p_1,\dots,p_i+k,\dots,p_n)\,,
\end{align}
where $\tg_i$ denote the couplings between leg $i$th and the emitting soft extended charged operators. 
Consider the momentum-space correlation function $\cA_{n+1}(k;p_1,\dots,p_n)$ with one soft Goldstone mode of momentum $k$ and $n$ hard insertions. Assuming soft factorization, we write the momentum-space correlation function with one additional soft momentum $k$ as a sum of contributions from the external legs:
\begin{align}
    \cA_{n+1}(k;p_1,\dots,p_n)
    =
    \sum_i
    \frac{\epsilon_{\mu_1\dots\mu_p}}
    {(p_i+k)^2+M_i^2+i\,\varepsilon}
    A_i^{\mu_1\dots\mu_p}(k,p_1,\dots,p_n)\,.
\end{align}
Here, the denominator on the rhs. arises from the propagator of the intermediate state carrying momentum $p_i+k$, which becomes nearly on shell in the soft limit $k\to 0$. The numerator $A_i^{\mu_1\dots\mu_p}$ encodes the corresponding soft emission vertex, with $\epsilon_{\mu_1\dots\mu_p}$ denoting the polarization tensor of the soft mode.
Under a gauge transformation of the Goldstone polarization,
\begin{align}
    \delta\epsilon_{\mu[p]}
    =
    k_{[\mu_1}\xi_{\mu_2\dots\mu_{p}]}\,,
\end{align}
gauge invariance requires
\begin{align}\label{extended Weinberg}
    \delta\cA_{n+1}=0
    \qquad\Longrightarrow\qquad
    \sum_i
    \frac{k_\mu}{(p_i+k)^2+M_i^2+i\varepsilon}
    A_i^{\mu\nu[p-1]}(k,p_1,\dots,p_n)
    =0\,.
\end{align}
In the soft limit, the propagator denominator reduces to $(p_i+k)^2+M_i^2\simeq 2p_i\cdot k$, assuming the hard external legs are on shell.

Unlike the case of a $0$-form symmetry, where the soft-emission vertex is naturally constructed from the hard momenta, the antisymmetric tensor structure of a higher-form soft theorem allows for additional possibilities. Since we are dealing with extended charged operators, a natural object to consider is a momentum-space current associated with the $i$-th compact object,
\begin{align}
    \cJ_i^{\mu[p]}(k)
    :=
    q_i\,p_i^{[\mu_1}\int_{\mathcal C_i}
    dX_i^{\mu_2}\wedge\cdots\wedge dX_i^{\mu_p]}
    \,e^{-i\, k\cdot X_i}\,,
\end{align}
where $\mathcal C_i$ is the $(p-1)$-dimensional support of the charged operator and $q_i$ its charge. For $p=1$, the integral is over a $0$-cycle and the expression reduces to the familiar momentum-dependent structure $q_i \,p_i^\mu$ corresponding to 0-form spin-1 case.\footnote{Indeed, inserting $A_i^\mu = q_i\,p_i^\mu\,\mathcal A_n$ into \eqref{extended Weinberg} and using
$(p_i+k)^2+M_i^2\simeq 2p_i\cdot k$, one recovers the standard Weinberg's soft theorem for a massless spin-1 gauge field.} Note that our ansatz for $\cJ^{\mu[p]}$ is different with the one in \cite{Berean-Dutcher:2025ohp} as it is supported by a $(p-1)$-dimensional volume.

For $p>1$, expanding the plane-wave factor in powers of the soft momentum, the zeroth-order contribution vanishes because $\mathcal C_i$ is a closed cycle. The leading contribution is therefore
\begin{align}\label{ansatz J}
    \cJ_i^{\mu[p]}(k)
    &=
    -i\,q_i\,k_\nu\,p_i^{[\mu_1}
    \int_{\mathcal C_i}
    dX_i^{\mu_2}\wedge\cdots\wedge dX_i^{\mu_p]}X_i^{\nu}
    +\mathcal O(k^2)
    \nn\\
    &\equiv
    -i\,q_i\,
    \mathcal V_i^{\mu[p]\,\nu}\,k_\nu
    +\mathcal O(k^2)\,,
\end{align}
where $\mathcal V_i^{\mu[p]\,\nu}$ encodes the first nonvanishing geometric moment of the compact object. This suggests an ansatz for the soft-emission vertex of the form
\begin{align}
    A_i^{\mu[p]}
    \sim
    \mathcal V_i^{\mu[p]\,\nu}\,k_\nu\,
    \mathcal K_i(p_i;p_1,\ldots,p_n)\,,
\end{align}
where $\mathcal K_i$ contains the remaining momentum dependence associated with the hard external leg, including its propagator pole. Its precise form depends on the interaction vertices of the theory. Thus, the geometric current supplies a natural source of antisymmetric tensor structures, while the hard-leg dynamics determines how these structures enter the soft-emission amplitude. We emphasize that this is not a unique realization, but rather a natural geometric parametrization of the soft contribution.

We next examine whether this construction is compatible with the gauge-invariance constraint on the soft-emission amplitude. Since $\mathcal V_i^{\mu[p]\,\nu}$ is not totally antisymmetric in all of its indices, gauge invariance is not manifest at the level of the geometric moment alone. To check this, we contract the soft momentum with the indices of the proposed vertex. When $k$ contracts with the hard momentum $p_i$, the resulting factor of $p_i\cdot k$ can cancel the external-leg propagator pole. On the other hand, contractions of $k$ with the worldvolume indices give terms of the schematic form
\begin{align}
    &p_i^{[\mu_2}\int_{\mathcal C_i}
    (k\cdot dX_i)\wedge dX_i^{\mu_3}\wedge\cdots\wedge dX_i^{\mu_p]}\,(k\cdot X_i)
    \nn\\
    &\qquad =
    \frac12\,p_i^{[\mu_2}\int_{\mathcal C_i}
    d\Big[(k\cdot X_i)^2\,
    dX_i^{\mu_3}\wedge\cdots\wedge dX_i^{\mu_p]}\Big]\,.
\end{align}
Although these terms do not involve a factor of $p_i\cdot k$ that could cancel the propagator pole, they vanish because the integrand is a total derivative on the closed cycle $\cC_i$. This argument extends to all orders in the soft-momentum expansion: using
\begin{align}
    k_\mu\,dX^\mu e^{-ik\cdot X}
    =i\,d\big(e^{-ik\cdot X}\big)\,,
\end{align}
one finds that every contribution in which $k$ contracts with a worldvolume index of the current~\eqref{ansatz J} reduces to a total derivative on $\mathcal C_i$; therefore these contributions vanish independently of the hard-leg propagator.

Due to this property of the geometric current, we may ask whether the construction admits a higher-spin generalization. Following the usual Weinberg-type approach, one may dress the geometric moment with additional powers of the hard momentum,
\begin{align}
    A_i^{\mu[p]}
    \;\longrightarrow\;
    A_i^{\mu[p]}{}_{\rho(s-1)}\,p_i^{\rho(s-1)}
    \;\sim\;
    k_\nu\,\mathcal V_i^{\mu[p]\,\nu}{}_{\rho(s-1)}
    \,p_i^{\rho(s-1)}\,.
\end{align}
Because the contributions involving $k\cdot dX$ vanish identically, the remaining gauge-invariance condition comes from contractions with the hard momenta. These contractions can cancel the external-leg propagator poles and impose constraints on the hard-particle couplings. Whether these constraints reduce to the usual Weinberg soft-theorem conditions, of the schematic form $\sum_i q_i\,p_i^{\rho(s-1)}(\cdots)=0$, depends on the detailed structure of the geometric moments and the hard-leg vertices. In the conventional setting, such conditions cannot be satisfied for $s\geq3$ and generic hard data unless the corresponding couplings vanish~\cite{Weinberg:1964ew}.

We have previously shown that the usual Weinberg soft-theorem constraints can be evaded by working with fields that carry chiral representations, as demonstrated for the case of a $0$-form symmetry in~\cite{Tran:2022amg,Tran:2025xbt}. We expect the same mechanism to apply in the present setting. More generally, one may also ask whether momentum-space differential operators, such as the orbital angular momentum appearing in subleading soft theorems, admit an analogous interpretation in terms of these geometric moments.


\section{Discussion}\label{sec:discussion}

In this work, we explore how extended objects can be incorporated into higher-spin gravity and, conversely, how the structures underlying higher-spin theories can be geometrized in terms of branes. In particular, we pull back the phase-space variables used to contract the free indices of higher-spin fields from the cotangent bundle of the target space to the brane worldvolume. This provides a natural geometric interpretation of higher-spin extensions of higher-form symmetries, in which these variables acquire the interpretation of worldvolume degrees of freedom of the extended objects.

On four-dimensional self-dual backgrounds of split signature, we find that a restricted notion of non-abelian gerbes can be defined when the higher-form fields take values in chiral representations. The flatness of the chiral background connection ensures that these fields transform consistently without requiring fake-flatness conditions, thereby allowing them to remain independent off-shell fields. However, we do not find a straightforward extension of this construction to higher dimensions, as the spin group no longer factorizes into independent chiral sectors.

Having defined phase-space higher-spin charges and the corresponding effective charges, we explore some of the associated symmetry operators and their algebras, including their realization in the presence of defects. A systematic study with more examples remains an interesting direction for future work. 

To explore the physical implications of higher-spin effects, we examine spontaneous breaking of higher-form symmetries and develop a framework for perturbatively computing correlation functions of extended operators. We then turn to soft theorems associated with extended objects, using moments of compactly supported currents as the main ingredient of our proposal. We show that, with the ansatz \eqref{ansatz J}, the usual Weinberg-like arguments can be extended to this setting. The ansatz is by no means unique, but it reproduces the standard soft theorem for 0-form symmetries and may therefore serve as a starting point for further investigations.

Finally, it would be interesting to put the formal tensionless limit, in which the brane reduces to a family of null worldlines, on a firmer footing and to develop a consistent quantization of membranes, a notoriously difficult problem~\cite{Collins:1976eg} that lies beyond the scope of the present work. Such a quantization might provide a connection between higher-spin gravity and tensionless strings and membranes, potentially shedding light on the non-locality of higher-spin interactions~\cite{Bekaert:2015tva,Sleight:2017pcz,Ponomarev:2017qab}.

\section*{Acknowledgment}
The author thanks Euihun Joung, Pantelis Panopoulos, and J. A. Rosabal for many useful discussions on different topics related to this work. He also acknowledges the informative talks delivered at the workshop ``2nd Vietnam High Energy Physics Meeting,'' organized by the Vietnam Academy of Science and Technology, which provided some useful background for this work. TT is supported by the National Research
Foundation of Korea (NRF) grant funded by the Korean government (MSIT) (RS-2025-00564305). 
\appendix

\section{Conventions and useful formulas}\label{app:formula}
Throughout the main text, we use the Leibniz rule $d(\alpha_p\wedge\beta_q)
    =d\alpha_p\wedge\beta_q
    +(-1)^p\alpha_p\wedge d\beta_q$ 
and the Hodge star operator
$\ast:\Omega^p(M_d)\to\Omega^{d-p}(M_d)$, defined by
\begin{subequations}
\begin{align}
    \ast\left(dx^{\mu_1}\wedge\cdots\wedge dx^{\mu_p}\right)
    &=
    \frac{1}{(d-p)!}
    \epsilon^{\mu_1\cdots\mu_p}{}_{\mu_{p+1}\cdots\mu_d}
    dx^{\mu_{p+1}}\wedge\cdots\wedge dx^{\mu_d},\\
    \ast\omega_p
    &=
    \frac{1}{p!(d-p)!}
    \omega_{\mu_1\cdots\mu_p}
    \epsilon^{\mu_1\cdots\mu_p}{}_{\mu_{p+1}\cdots\mu_d}
    dx^{\mu_{p+1}}\wedge\cdots\wedge dx^{\mu_d}.
\end{align}
\end{subequations}
Here and below, $\epsilon^{\mu_1\cdots\mu_d}$ denotes the Levi-Civita tensor, with indices raised using the metric. The square of the Hodge star is $ \ast^2\big|_{\Omega^p(M_d)}
    =(-1)^{p(d-p)+t}$, 
where $t$ is the number of negative eigenvalues of the metric. Next, the inner product of two $p$-forms is given by
\begin{align}
    \int_{M_d}\alpha_p\wedge\ast\beta_p
    =\frac{1}{p!}\int_{M_d}d{\rm Vol}\,
    \alpha_{\mu[p]}\beta^{\mu[p]}\,,\quad d{\rm Vol}
    =\frac{1}{d!}\epsilon_{\mu_1\cdots\mu_d}
    dx^{\mu_1}\wedge\cdots\wedge dx^{\mu_d}\,.
\end{align}
In local coordinates, for Lorentzian signature,
$d{\rm Vol}=\sqrt{-g}\,d^dx$, with the orientation chosen consistently. We also make use of the following contraction identities for the Levi-Civita tensor:
\begin{align}
    \epsilon^{\mu_1\cdots\mu_k}{}_{\rho_{k+1}\cdots\rho_d}
    \epsilon_{\nu_1\cdots\nu_k}{}^{\rho_{k+1}\cdots\rho_d}
    &=
    (-1)^t\,k!(d-k)!\,
    \delta^{\mu_1\cdots\mu_k}_{\nu_1\cdots\nu_k},\\
    \epsilon_{\mu_1\cdots\mu_k\nu_{k+1}\cdots\nu_d}
    \epsilon^{\rho_1\cdots\rho_k\nu_{k+1}\cdots\nu_d}
    &=(-1)^t\,
    (d-k)!\,
    \delta^{\rho_1\cdots\rho_k}_{\mu_1\cdots\mu_k},
\end{align}
where $\delta^{\mu_1\cdots\mu_p}_{\nu_1\cdots\nu_p}
    =\delta^{[\mu_1}{}_{\nu_1}\cdots
    \delta^{\mu_p]}{}_{\nu_p}$ 
is the generalized Kronecker delta. For a $p$-form $\omega_p$, 
\begin{subequations}
\begin{align}
    \ast \nabla\omega_p
    &=
    \frac{1}{(d-p-1)!}
    \nabla_{[\mu_1}\omega_{\mu_2\cdots\mu_{p+1}]}
    \epsilon^{\mu_1\cdots\mu_{p+1}}{}_{\nu_{p+2}\cdots\nu_d}
    dx^{\nu_{p+2}}\wedge\cdots\wedge dx^{\nu_d},\\
    \nabla\ast\omega_p
    &=
    \frac{1}{p!(d-p)!}
    \nabla_\alpha\omega_{\mu_1\cdots\mu_p}
    \epsilon^{\mu_1\cdots\mu_p}{}_{\mu_{p+1}\cdots\mu_d}
    dx^\alpha\wedge dx^{\mu_{p+1}}\wedge\cdots\wedge dx^{\mu_d}.
\end{align}
\end{subequations}
The divergence of a $p$-form is naturally obtained by applying the Hodge star twice around its exterior derivative. We define the codifferential $\nabla^{\dagger}:\Omega^p(M_d)\longrightarrow\Omega^{p-1}(M_d)$ by
\begin{align}
    \nabla^\dagger
    :=(-)^{d(p+1)+t+1}\,\ast \nabla\ast\,,
\end{align}
so that $(\nabla^\dagger\omega_p)_{\mu_2\cdots\mu_p}
    =-\nabla^\alpha\omega_{\alpha\mu_2\cdots\mu_p}$. 
Consequently, for a vector-valued $p$-form current $J_p^Y$, we have
\begin{align}
    \ast \nabla\!\ast J_p^{\Y}
    =
    (-1)^{d(p+1)+t}
    \nabla_\mu J_{\Y}^{\mu}{}_{\nu_2\cdots\nu_p}
    dx^{\nu_2}\wedge\cdots\wedge dx^{\nu_p}.
\end{align}
Here, we use $\nabla$ rather than $d$ to denote the exterior covariant derivative, allowing all differential forms to carry indices valued in an internal vector bundle. Accordingly, $\nabla$ acts on both the spacetime form indices and the internal fiber indices, while the Hodge star acts only on the spacetime form indices.

In the main text, we also occasionally use the language of homological algebra (see \cite{nakahara2018geometry} for a review). We therefore summarize the relevant concepts and conventions used in this work here. 
A $p$-dimensional submanifold $\Sigma_p\subset M_d$ defines a $p$-chain. Given a boundary operator $\partial:C_p(M_d)\to C_{p-1}(M_d)$ satisfying $\partial^2=0$, the chain is called a $p$-cycle if $\partial\Sigma_p=0$. Two such cycles, $\Sigma_p$ and $\Sigma_p'$, are said to be homologous if their difference is the boundary of a $(p+1)$-chain, $\Sigma_p-\Sigma_p'=\partial B_{p+1}$. The corresponding equivalence classes form the homology group $H_p(M_d)=\ker\partial_p/\operatorname{im}\partial_{p+1}$. 

The relation between homology and differential forms is encoded in Stokes' theorem. For forms carrying internal fiber indices, integrals are frame-dependent unless the fiber indices are contracted with parallel sections. When the connection acting on the fiber indices is flat, one can choose a frame in which it vanishes. In such a frame, $\nabla=d$ on the fiber indices, and Stokes' theorem holds componentwise,
\begin{align}
    \int_{\Sigma_{p+1}}\nabla\alpha_p=\int_{\partial\Sigma_{p+1}}\alpha_p\,.
\end{align}
This is the case in flat spacetime and, for chiral fields, on the half-flat backgrounds of Section~\ref{sec:SD gerbes}. For non-flat connections, this identity does not hold in general. Applying Stokes' theorem to the Hodge dual of a current gives the corresponding Gauss law $\int_{\mathcal V}\nabla\ast J_p^{\Y}
    =
    \int_{\partial\mathcal V}\ast J_p^{\Y}$. 
Thus, the integral of the current divergence over a region is determined by the flux through its boundary. When the current is conserved, the flux is invariant under continuous deformations of the integration cycle that do not cross sources or singularities.

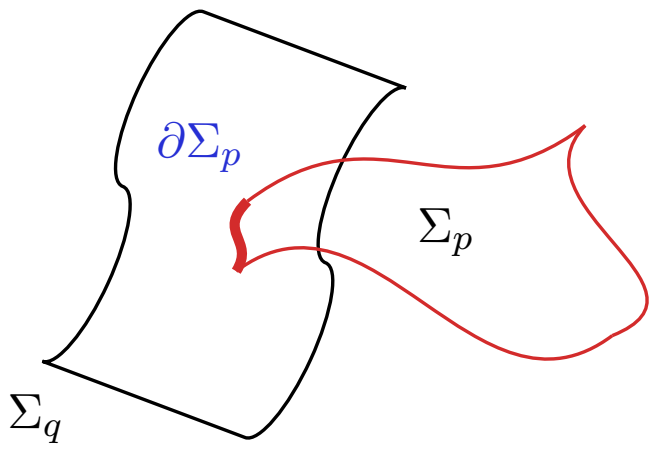
\begin{figure}[ht!]
    \centering
    {\scalebox{0.85}{{\input{defect}}}}
    \caption{A $(p-1)$-brane ending on a $(q-1)$-brane, with $\partial[\Sigma_p]\in H_{p-1}(\Sigma_q)$.}
\end{figure}

When the $p$-chain $\Sigma_p$ ends on another $q$-chain $\Sigma_q$, so that $\partial\Sigma_p\subset\Sigma_q$, the ordinary homology is no longer the appropriate language, and we should instead consider the relative homology of the pair $(M_d,\Sigma_q)$. The relevant chain complex is the quotient
\begin{align}
    C_\bullet(M_d,\Sigma_q)
    :=C_\bullet(M_d)/C_\bullet(\Sigma_q).
\end{align}
Since $\partial\Sigma_p$ is supported on $\Sigma_q$, it vanishes in the quotient chain complex, and $\Sigma_p$ thus defines a relative cycle in $C_\bullet(M_d,\Sigma_q)$, i.e. $[\Sigma_p]\in H_p(M_d,\Sigma_q)$. Applying Stokes' theorem to this relative chain gives $\int_{\Sigma_p}\nabla\alpha_{p-1}
    =
    \int_{\partial\Sigma_p}\alpha_{p-1}$, 
where the right-hand side is now an integral over a cycle supported on $\Sigma_q$. The connecting homomorphism
\begin{align}
    \delta:H_p(M_d,\Sigma_q)\longrightarrow H_{p-1}(\Sigma_q),
    \qquad
    \delta[\Sigma_p]=[\partial\Sigma_p],
\end{align}
then identifies the homology class of the boundary on $\Sigma_q$, which can be viewed as a lower-dimensional defect. In this way, the relative homology class characterizes the bulk brane together with its allowed boundary on the supporting brane.

\section{First-order worldvolume action}\label{app:worldvolume}
A $p$-brane moving through spacetime sweeps out a worldvolume $\Sigma_{p+1}$
parametrized by $X^\mu(\tau,\sigma^i)$, with $(\tau,\sigma^1,\dots,\sigma^{p})$
the brane coordinates. Its propagation is governed by the Nambu--Goto action
\begin{align}
    S^{p\text{-brane}}_{\rm NG}[X]
    =-T\int_{\Sigma_{p+1}}d\tau\,d^p\sigma\,\sqrt{-\det(g_{ab})}\,,
    \label{eq:NG}
\end{align}
where $g_{ab}=G_{\mu\nu}(X)\,\p_aX^{\mu}\,\p_bX^{\nu}$ is the induced metric.
The square root in the above obstructs the usual Legendre transform. To
overcome such obstacle, we first decompose
\begin{align}
    g_{ab}=\begin{pmatrix}
        -N^2+g_{ij}N^iN^j & g_{ij}N^{j}\\
        g_{ij}N^j & g_{ij}
    \end{pmatrix}\,,
    \label{eq:ADM}
\end{align}
where $N$ is the lapse, $N^i$ are the shift functions, and
$g_{ij}=G_{\mu\nu}(X)\,\p_iX^{\mu}\,\p_jX^{\nu}$ is the metric induced on a
slice of constant $\tau$. With this, $ \det(g_{ab})=-N^2\det(g_{ij})$ 
and the square root no longer involves the velocities: all $\dot X^{\mu}$ dependence now lies inside the lapse. As $g_{0i}=g_{ij}N^j$, we find that
\begin{align}
    N^i=g^{ij}G_{\mu\nu}(X)\,\dot X^{\mu}\,\p_jX^{\nu}\,.
\end{align}
With the shift being the projection of the brane velocity onto the spatial
directions of the worldvolume, we can introduce the following vector
\begin{align}
    V^{\mu}\equiv\dot X^{\mu}-N^i\p_iX^{\mu}\,,\qquad V^2=-N^2\,.
    \label{eq:Vdef}
\end{align}
Substituting back into \eqref{eq:NG}, we find
\begin{align}
    S^{p\text{-brane}}_{\rm NG}[X]
    =-T\int d\tau\,d^p\sigma\,\sqrt{-V^2}\,\sqrt{\det(g_{ij})}\,,
    \label{eq:NGsplit}
\end{align}
At this stage, we can pass to the second-order formulation by introducing the ``einbein'' $\lambda$ and consider the action
\begin{align}
    S^{p\text{-brane}}[X,\lambda]
    =\frac12\int d\tau\,d^p\sigma\left[
        \frac{1}{\lambda}\,G_{\mu\nu}(X)V^{\mu}V^{\nu}
        -\lambda\,T^2\det(g_{ij})\right]\,,
    \label{eq:einbein-brane}
\end{align}
similar to what one does to a worldline. The conjugate momentum is therefore
\begin{align}
    P_{\mu}=\frac{1}{\lambda}V_{\mu}\qquad \Leftrightarrow \qquad \dot X^{\mu}=\lambda P^{\mu}+N^i\p_iX^{\mu}\,.
\end{align}
As $P_{\mu}\p_iX^{\mu}=0$, we can promote $N^i\to \lambda^i$ -- a shift-like Lagrangian multiplier that hosts the constraint $\cH_i:=P_{\mu}\p_iX^{\mu}\approx 0$. The first-order action is then
\begin{align}
    S^{p\text{-brane}}[X,P]=\int d\tau\,d^p\sigma\,
        \Big(P_{\mu}\dot X^{\mu}
        -\frac{\lambda}{2}\,\cH-\lambda^i\,\cH_i\Big)\,,
\end{align}
where $\cH:=P^2+T^2\det(g_{ij})\approx 0$ is the mass-shell constraint.
\section{Gerbes and higher gauge structures}\label{app:gerbes}
This appendix provides supplementary material for the discussion in Section~\ref{sec:4}.

\begin{defn}[Gerbe]
A gerbe over a topological space $M$ is a stack of groupoids $\cG$, whose points carry objects and their isomorphisms. It satisfies two conditions: for every point $\tp\in M$, there exists an open
    neighbourhood $U_{\tp}$ such that $\cG(U_{\tp})$
    is non-empty; and objects defined over different open subsets are related by transition isomorphisms on their overlaps, subject to suitable cocycle conditions. These conditions ensure that local data can be consistently glued into a global structure. Thus, a gerbe can be viewed as a categorification of a fibre bundle, with groupoids replacing the fibres. In fact, it is locally equivalent to the classifying stack $BG=[\ast/G]$ of a group $G$, where $\ast$ denotes
a point.
\end{defn}
For the sake of a consistent discussion, we adopt a convention in which a $\mg$-valued $p$-form gauge field $\omega_p^R$, transforming in a representation $R$, provides the connective data of a $G$-bundle $p$-gerbe. An ordinary principal bundle with connection thus corresponds to $p=1$, i.e. a 1-gerbe. For abelian $G$, the global structure of a $p$-gerbe is classified by the iterated classifying space $B^pG$. A familiar example is the Kalb--Ramond 2-form field $B$ in string theory, which in our convention provides the connective data of a $U(1)$ 2-gerbe (the usual $U(1)$ bundle gerbe in the more common terminology). More generally, one may need the classifying space $B\cG_p$ of a Lie $p$-group $\cG_p$~\cite{Breen:2001ie,baez2005higher}.
\paragraph{Transition functions and compatibility conditions.} To define a $\mathfrak g$-valued $p$-form $\omega_{\boldsymbol{p}}$ on a $G$-bundle $p$-gerbe over $M$, we need connective data that relates the local fields on overlapping patches $U_i\equiv U_{\tp_i}$. Such gluing data must be specified not only on pairwise overlaps but also on higher intersections, reflecting the hierarchy of gauge-for-gauge transformations.

Let $\cU=\{U_i\}_{i\in I}$ be a good cover, and $U_{i_1\dots i_n}:=U_{i_1}\cap\dots\cap U_{i_n}$ multiple intersections. Over each patch, we consider a local object $\Obj(U_i)$, representing the local trivialization of the higher bundle. These local objects are glued by transition 1-morphisms $t_{ij}$ over double intersections. On multiple intersections, the transition morphisms are themselves related by higher morphisms, which we abusively denote schematically by $t$ with additional indices. These gluing data form a hierarchy of morphisms, with composition associative and coherent up to higher isomorphisms.

For ordinary gauge fields $\omega_1$, the 1-morphisms subject to the usual cocycle condition on triple intersections, 
\begin{align}
    t_{12}\cdot t_{23}=t_{13}\,,
\end{align}
are sufficient to describe the finite gauge transformation of $\omega_1$. In a higher-categorical setting, the above compatibility condition can be relaxed by introducing a 2-morphism,
\begin{align}
    t_{2;13}:t_{12}\cdot t_{23}\rightarrow t_{13}
    \qquad \longleftrightarrow \quad
    \parbox{100pt}{\scalebox{0.57}{{\input{2cocycle}}}}
\end{align}
which identifies the composite transition through $U_2$ with a direct transition from $U_1$ to $U_3$. These 2-morphisms must themselves satisfy coherence conditions on higher intersections,
\begin{align}
    t_{2;13}\cdot t_{3;14}=t_{3;24}\cdot t_{2;14}
    \qquad \longleftrightarrow \quad \ \ 
    \parbox{200pt}{\scalebox{0.57}{{\input{3cocycle}}}}
\end{align}
ensuring consistency between different compositions. This hierarchy can be continued by considering more general higher morphisms, represented geometrically by higher-dimensional cells.

\section{On chiral representations}\label{app:chiral}
This appendix provides supporting details for some of the claims made in Section \ref{sec:SD gerbes}. We elaborate on the isomorphisms between spin groups and the corresponding twistor groups in four-dimensional split-signature and six-dimensional Lorentzian spaces. 

\subsection{Four dimensions}

In four dimensional spacetime with split signature, the Lorentz group is $SO(2,2)$ with $\mathrm{Spin}(2,2)\simeq SL(2,\mathbb{R})_L\times SL(2,\mathbb{R})_R$ as its double cover. Thus, irreps of $\mathrm{Spin}(2,2)$ can be labeled by a pair of $SL(2,\mathbb{R})$ spins $(j_L,j_R)$, and be written as $\varphi_{\alpha(m)\,\dot\alpha(n)}$ where $m=2j_L$ and $n=2j_R$. Here, the dotted spinor indices are introduced merely for convenience. The correspondence between vectors and bispinors is established using \emph{split} quaternionic matrices
\begin{align}
    \sigma^a=(\mathds{1},\sigma_1,i\,\sigma_2,\sigma_3)\,,\qquad a=1,2,3,4\,,
\end{align}
where $\sigma^i$ are the Pauli matrices. A vector $V^a$ can then be represented as a bispinor:
\begin{align}
    V^{\alpha\dot\alpha}
    =V^a\sigma_a^{\alpha\dot\alpha}\,,\qquad \alpha=1,2\,,\quad \dot\alpha=1,2\,.
\end{align}
The soldering form $\te^{\ta}_a$ can thus be converted to $\te^{\alpha\dot\alpha}_a$. We have the following relations
\begin{align}
    \te^{\alpha\dot\alpha}\wedge \te^{\beta\dot\beta}&=+\frac{1}{2}\epsilon^{\alpha\beta}\tH^{\dot\alpha\dot\beta}+\frac{1}{2}\epsilon^{\dot\alpha\dot\beta}\tH^{\alpha\beta}\,,\\
    \te^{\alpha\dot\alpha}\wedge\tH^{\beta\beta}&=-\frac{1}{3}\epsilon^{\alpha\beta}\cH^{\beta\dot\alpha}\,,\qquad \te^{\alpha\dot\alpha}\wedge \tH^{\dot\beta\dot\beta}=\frac{1}{3}\epsilon^{\dot\alpha\dot\beta}\cH^{\alpha\dot\beta}\,,\\
    \tH_{\alpha\alpha}\wedge \tH^{\alpha\alpha}&=2\det(\te)\,d{\rm Vol}=-\tH_{\dot\alpha\dot\alpha}\wedge \tH^{\dot\alpha\dot\alpha}\,.
\end{align}
where 
\begin{align}
    \tH^{\alpha\beta}=\te^{(\alpha}{}_{\dot\alpha}\wedge \te^{\beta)\dot\alpha}\,,\quad \tH^{\dot\alpha\dot\beta}=\te_{\alpha}{}^{(\dot\alpha}\wedge\te^{\alpha\dot\beta)}\,,\quad \cH^{\alpha\dot\beta}=e^{\alpha}{}_{\dot\alpha}\wedge \tH^{\dot\beta\dot\alpha}\,,\quad \te_{\gamma}{}^{\dot\alpha}\wedge \tH^{\gamma\beta}=-\cH^{\beta\dot\alpha}\,.
\end{align}
In the main text, we have used the fact that
\begin{align}
    D^2\xi
    =\frac{1}{2}\Big(
    H^{\alpha\beta}[D_{\alpha\dot\alpha},D_{\beta}{}^{\dot\alpha}]
    +H^{\dot\alpha\dot\beta}
    [D_{\alpha\dot\alpha},D^{\alpha}{}_{\dot\beta}]
    \Big)\xi\,.
\end{align}
For a chiral field $\xi=\xi^{\gamma(2s)}$, transforming in a representation of $SL(2,\mathbb R)_L$, only the first commutator acts nontrivially on its spinorial indices. In particular, on a Ricci-flat background, we have
\begin{align}
    [D_{\alpha\dot\alpha},D_{\beta}{}^{\dot\alpha}]
    \xi^\gamma
    =\mathcal R_{\alpha\beta}{}^\gamma{}_\delta
    \xi^\delta\,,
\end{align}
where $\mathcal R_{\alpha\beta\gamma\delta}$ denotes the self-dual component of the background Weyl curvature. Thus, imposing $\mathcal R_{\alpha\beta\gamma\delta}=0$ ensures that the covariant derivatives commute when acting on fields carry chiral representations \cite{Krasnov:2021nsq}. This allows us to consistently define the globally covariant field strength $\mathcal F(\omega_p)$ since there is no obstruction from the curvature.

Note that besides the differential gauge symmetry, $\omega_{p}$ also admits a local Lorentz symmetry, sometimes called Stueckelberg shift symmetry, which can be used to eliminate redundant components of the gauge field.
\subsection{Six dimensions}
In six dimensions, we have the isomorphisms $\mathrm{Spin}(5,1)\simeq SU^*(4)$. The invariant tensors of $SU^*(4)$ are $\epsilon_{ABCD}$ and $\delta_A{}^B$. In this realization, the vector representation is described by an antisymmetric bispinor,
\begin{align}
    V^a\longmapsto V^{AB}=-V^{BA},
    \qquad
    V_{AB}=\frac12\epsilon_{ABCD}V^{CD}.
\end{align}
Accordingly, the vielbein can be represented as an antisymmetric bispinor $\te^{AB}=-\te^{BA}$. Moreover, the two-form representation is isomorphic to the adjoint representation of $SU^*(4)$, since $\wedge^2\boldsymbol 6\simeq\boldsymbol{15}$. It is therefore natural to introduce the two-form \cite{Basile:2024raj}
\begin{align}
    \tH_A{}^E
    :=\frac12\epsilon_{ABCD}\,
    \te^{BC}\wedge\te^{DE},
\end{align}
which is traceless and thus transforms in the adjoint representation. Similarly, the three-form representation decomposes as $\wedge^3\boldsymbol 6
    \simeq\boldsymbol{20}
    \simeq\boldsymbol{10}\oplus\overline{\boldsymbol{10}}$. The two irreducible components can be represented by symmetric spinors with two upper and two lower indices, respectively:
\begin{align}
    \mathcal H^{AB}
    :=\te^{C(A}\wedge\tH_C{}^{B)},\qquad \mathcal H_{AB}
    :=\tH_{(A}{}^C\wedge\te_{B)C}.
\end{align}
In Lorentzian signature, these two components correspond to the self-dual and anti-self-dual three-forms, with the assignment depending on the orientation convention.

We now consider the curvature obstruction to defining covariant higher-form field strengths. On a Ricci-flat background, the Riemann tensor is entirely determined by the Weyl tensor, which transforms in the irreducible $84$-dimensional representation of $SU^*(4)$. In spinorial notation, it is represented by
\begin{align}
    \cR_{AB}{}^{CD}
    =\cR_{(AB)}{}^{(CD)},
    \qquad
    \cR_{AB}{}^{CB}=0.
\end{align}
Unlike in four dimensions, the fundamental and antifundamental representations of $SU^*(4)$ do not correspond to independent factors of the spin group. Consequently, restricting a gauge field to carry only upper or only lower spinor indices does not, by itself, eliminate the curvature obstruction.

A possible way to satisfy the integrability condition is to choose a representation $\rho$ of $SU^*(4)$ such that the curvature acts trivially on the field:
\begin{align}
    \rho(\cR)\omega_p=0.
\end{align}
For a generic Ricci-flat background, however, the Weyl curvature has no nonzero invariant vectors in a nontrivial irreducible representation. Thus, without imposing further restrictions on the background geometry, the only universally available choice is the trivial Lorentz representation. In this case, $\omega_p$ is an ordinary differential $p$-form as far as the Lorentz group is concerned.

\footnotesize
\bibliographystyle{JHEP-2}
\bibliography{dual.bib}


\end{document}

%% file: defect.tex
  
\tikzset {_dj8xamh9q/.code = {\pgfsetadditionalshadetransform{ \pgftransformshift{\pgfpoint{0 bp } { 0 bp }  }  \pgftransformrotate{0 }  \pgftransformscale{2 }  }}}
\pgfdeclarehorizontalshading{_w4c5evkqb}{150bp}{rgb(0bp)=(1,1,1);
rgb(37.5bp)=(1,1,1);
rgb(43.54166848318918bp)=(0.77,0.77,0.77);
rgb(50.059525626046316bp)=(0.77,0.75,0.75);
rgb(56.56746455601284bp)=(0.58,0.57,0.57);
rgb(62.5bp)=(0,0,0);
rgb(100bp)=(0,0,0)}
\tikzset{_k22pf0vxl/.code = {\pgfsetadditionalshadetransform{\pgftransformshift{\pgfpoint{0 bp } { 0 bp }  }  \pgftransformrotate{0 }  \pgftransformscale{2 } }}}
\pgfdeclarehorizontalshading{_vn87p0tul} {150bp} {color(0bp)=(transparent!0);
color(37.5bp)=(transparent!0);
color(43.54166848318918bp)=(transparent!0);
color(50.059525626046316bp)=(transparent!0);
color(56.56746455601284bp)=(transparent!0);
color(62.5bp)=(transparent!10);
color(100bp)=(transparent!10) } 
\pgfdeclarefading{_63tn9h600}{\tikz \fill[shading=_vn87p0tul,_k22pf0vxl] (0,0) rectangle (50bp,50bp); } 
\tikzset{every picture/.style={line width=0.75pt}} 

\begin{tikzpicture}[x=0.75pt,y=0.75pt,yscale=-1,xscale=1]

\path  [shading=_w4c5evkqb,_dj8xamh9q,path fading= _63tn9h600 ,fading transform={xshift=2}] (41.43,363.24) .. controls (45.56,364.79) and (54.23,354.5) .. (60.79,340.26) .. controls (67.35,326.02) and (69.32,313.21) .. (65.19,311.66) .. controls (61.06,310.1) and (63.03,297.3) .. (69.59,283.06) .. controls (76.15,268.81) and (84.82,258.53) .. (88.95,260.08) -- (148.76,282.59) .. controls (144.63,281.03) and (135.96,291.32) .. (129.4,305.56) .. controls (122.84,319.81) and (120.87,332.61) .. (125,334.17) .. controls (129.13,335.72) and (127.16,348.53) .. (120.6,362.77) .. controls (114.04,377.01) and (105.37,387.3) .. (101.24,385.74) -- cycle ; 
 \draw   (41.43,363.24) .. controls (45.56,364.79) and (54.23,354.5) .. (60.79,340.26) .. controls (67.35,326.02) and (69.32,313.21) .. (65.19,311.66) .. controls (61.06,310.1) and (63.03,297.3) .. (69.59,283.06) .. controls (76.15,268.81) and (84.82,258.53) .. (88.95,260.08) -- (148.76,282.59) .. controls (144.63,281.03) and (135.96,291.32) .. (129.4,305.56) .. controls (122.84,319.81) and (120.87,332.61) .. (125,334.17) .. controls (129.13,335.72) and (127.16,348.53) .. (120.6,362.77) .. controls (114.04,377.01) and (105.37,387.3) .. (101.24,385.74) -- cycle ; 

\draw [color={rgb, 255:red, 211; green, 43; blue, 43 }  ,draw opacity=1 ]   (102,316) .. controls (142,286) and (161.67,323.67) .. (201.67,293.67) ;
\draw [color={rgb, 255:red, 211; green, 43; blue, 43 }  ,draw opacity=1 ]   (98.67,336.67) .. controls (138.67,306.67) and (169.67,385.67) .. (209.67,355.67) ;
\draw [color={rgb, 255:red, 211; green, 43; blue, 43 }  ,draw opacity=1 ][line width=2.25]    (98.67,336.67) .. controls (104.49,327.38) and (92.49,325.38) .. (102,316) ;
\draw [color={rgb, 255:red, 211; green, 43; blue, 43 }  ,draw opacity=1 ]   (209.67,355.67) .. controls (244.11,341.89) and (179.11,317.39) .. (201.67,293.67) ;

\draw (150.66,316.43) node [anchor=north west][inner sep=0.75pt]  [rotate=-0.28]  {$\Sigma _{p}$};
\draw (29.66,371.43) node [anchor=north west][inner sep=0.75pt]  [rotate=-0.28]  {$\Sigma _{q}$};
\draw (73.69,291.39) node [anchor=north west][inner sep=0.75pt]  [color={rgb, 255:red, 38; green, 47; blue, 212 }  ,opacity=1 ,rotate=-0.41]  {$\partial \Sigma _{p}$};

\end{tikzpicture}

%% file: 2cocycle.tex
\tikzset{every picture/.style={line width=0.75pt}} 

\begin{tikzpicture}[x=0.75pt,y=0.75pt,yscale=-1,xscale=1]

\draw    (30.61,170.11) -- (109.86,51.05) ;
\draw [shift={(71.01,109.42)}, rotate = 123.65] [fill={rgb, 255:red, 0; green, 0; blue, 0 }  ][line width=0.08]  [draw opacity=0] (5.36,-2.57) -- (0,0) -- (5.36,2.57) -- (3.56,0) -- cycle    ;
\draw    (109.86,51.05) -- (189.42,170.33) ;
\draw [shift={(150.41,111.86)}, rotate = 236.3] [fill={rgb, 255:red, 0; green, 0; blue, 0 }  ][line width=0.08]  [draw opacity=0] (5.36,-2.57) -- (0,0) -- (5.36,2.57) -- (3.56,0) -- cycle    ;
\draw [color={rgb, 255:red, 74; green, 144; blue, 226 }  ,draw opacity=1 ][line width=1.5]    (30.61,170.11) -- (189.42,170.33) ;
\draw [shift={(113.21,170.23)}, rotate = 180.08] [fill={rgb, 255:red, 74; green, 144; blue, 226 }  ,fill opacity=1 ][line width=0.08]  [draw opacity=0] (6.43,-3.09) -- (0,0) -- (6.43,3.09) -- (4.27,0) -- cycle    ;
\draw  [color={rgb, 255:red, 208; green, 2; blue, 27 }  ,draw opacity=1 ] (104.8,123.41) -- (107.53,123.41) -- (107.55,87.37) -- (113.02,87.37) -- (113.01,123.41) -- (115.75,123.41) -- (110.26,147.44) -- cycle ;

\draw (36.83,102.82) node [anchor=north west][inner sep=0.75pt]  [rotate=-303.64]  {$t_{12}$};
\draw (168.41,81.92) node [anchor=north west][inner sep=0.75pt]  [rotate=-55.19]  {$t_{23}$};
\draw (100.2,176.08) node [anchor=north west][inner sep=0.75pt]  [rotate=-359.39]  {$t_{13}$};
\draw (1.33,165.98) node [anchor=north west][inner sep=0.75pt]  [rotate=0]  {$\mathsf{Obj}_1$};
\draw (98.2,31.15) node [anchor=north west][inner sep=0.75pt]  [rotate=0]  {$\mathsf{Obj}_2$};
\draw (188.66,165.43) node [anchor=north west][inner sep=2.75pt]  [rotate=0]  {$\mathsf{Obj}_3$};
\draw (115.75,128.41) node [anchor=north west][inner sep=0.75pt]  [rotate=-0.03]  {$t_{\textcolor[rgb]{0.82,0.01,0.11}{2} ;13}$};

\end{tikzpicture}

%% file: 3cocycle.tex
\tikzset{every picture/.style={line width=0.75pt}} 

\begin{tikzpicture}[x=0.75pt,y=0.75pt,yscale=-1,xscale=1]

\draw [color={rgb, 255:red, 74; green, 144; blue, 226 }  ,draw opacity=1 ][line width=1.5]    (270.25,169.58) -- (420.5,169.58) ;
\draw [shift={(348.58,169.58)}, rotate = 180] [fill={rgb, 255:red, 74; green, 144; blue, 226 }  ,fill opacity=1 ][line width=0.08]  [draw opacity=0] (6.43,-3.09) -- (0,0) -- (6.43,3.09) -- (4.27,0) -- cycle    ;
\draw    (270.25,169.58) -- (270.75,20.33) ;
\draw [shift={(270.5,93.56)}, rotate = 90.19] [fill={rgb, 255:red, 0; green, 0; blue, 0 }  ][line width=0.08]  [draw opacity=0] (5.36,-2.57) -- (0,0) -- (5.36,2.57) -- (3.56,0) -- cycle    ;
\draw    (420.5,169.58) -- (421,20.33) ;
\draw [shift={(420.74,97.86)}, rotate = 270.19] [fill={rgb, 255:red, 0; green, 0; blue, 0 }  ][line width=0.08]  [draw opacity=0] (5.36,-2.57) -- (0,0) -- (5.36,2.57) -- (3.56,0) -- cycle    ;
\draw    (270.75,20.33) -- (421,20.33) ;
\draw [shift={(347.28,20.33)}, rotate = 180] [fill={rgb, 255:red, 0; green, 0; blue, 0 }  ][line width=0.08]  [draw opacity=0] (5.36,-2.57) -- (0,0) -- (5.36,2.57) -- (3.56,0) -- cycle    ;
\draw [color={rgb, 255:red, 74; green, 144; blue, 226 }  ,draw opacity=1 ][line width=1.5]    (470.5,169.33) -- (620.75,169.33) ;
\draw [shift={(548.83,169.33)}, rotate = 180] [fill={rgb, 255:red, 74; green, 144; blue, 226 }  ,fill opacity=1 ][line width=0.08]  [draw opacity=0] (6.43,-3.09) -- (0,0) -- (6.43,3.09) -- (4.27,0) -- cycle    ;
\draw    (470.5,169.33) -- (471,20.08) ;
\draw [shift={(470.75,93.31)}, rotate = 90.19] [fill={rgb, 255:red, 0; green, 0; blue, 0 }  ][line width=0.08]  [draw opacity=0] (5.36,-2.57) -- (0,0) -- (5.36,2.57) -- (3.56,0) -- cycle    ;
\draw    (620.75,169.33) -- (620,20.33) ;
\draw [shift={(620.39,97.73)}, rotate = 269.71] [fill={rgb, 255:red, 0; green, 0; blue, 0 }  ][line width=0.08]  [draw opacity=0] (5.36,-2.57) -- (0,0) -- (5.36,2.57) -- (3.56,0) -- cycle    ;
\draw    (471,20.08) -- (620,20.33) ;
\draw [shift={(546.9,20.21)}, rotate = 180.1] [fill={rgb, 255:red, 0; green, 0; blue, 0 }  ][line width=0.08]  [draw opacity=0] (5.36,-2.57) -- (0,0) -- (5.36,2.57) -- (3.56,0) -- cycle    ;
\draw [color={rgb, 255:red, 65; green, 117; blue, 5 }  ,draw opacity=1 ][line width=0.75]  [dash pattern={on 2.25pt off 2.25pt}]  (270.25,169.58) -- (421,20.33) ;
\draw [shift={(349.11,91.51)}, rotate = 135.29] [fill={rgb, 255:red, 65; green, 117; blue, 5 }  ,fill opacity=1 ][line width=0.08]  [draw opacity=0] (8.4,-2.1) -- (0,0) -- (8.4,2.1) -- cycle    ;
\draw [color={rgb, 255:red, 65; green, 117; blue, 5 }  ,draw opacity=1 ] [dash pattern={on 2.25pt off 2.25pt}]  (471,20.08) -- (620.75,169.33) ;
\draw [shift={(548.85,97.67)}, rotate = 224.9] [fill={rgb, 255:red, 65; green, 117; blue, 5 }  ,fill opacity=1 ][line width=0.08]  [draw opacity=0] (7.2,-1.8) -- (0,0) -- (7.2,1.8) -- cycle    ;
\draw  [color={rgb, 255:red, 208; green, 2; blue, 27 }  ,draw opacity=1 ] (310.35,68.23) -- (312.28,66.29) -- (288.6,42.61) -- (292.47,38.73) -- (316.16,62.42) -- (318.09,60.49) -- (330.01,80.15) -- cycle ;
\draw  [color={rgb, 255:red, 208; green, 2; blue, 27 }  ,draw opacity=1 ] (344.8,135.49) -- (347.53,135.49) -- (347.53,101.99) -- (353.01,101.99) -- (353.01,135.49) -- (355.75,135.49) -- (350.27,157.83) -- cycle ;
\draw  [color={rgb, 255:red, 208; green, 2; blue, 27 }  ,draw opacity=1 ] (572.45,59.74) -- (574.39,61.67) -- (598.08,37.98) -- (601.95,41.86) -- (578.26,65.54) -- (580.2,67.48) -- (560.53,79.4) -- cycle ;
\draw  [color={rgb, 255:red, 208; green, 2; blue, 27 }  ,draw opacity=1 ] (534.8,135.49) -- (537.53,135.49) -- (537.53,101.99) -- (543.01,101.99) -- (543.01,135.49) -- (545.75,135.49) -- (540.27,157.83) -- cycle ;

\draw (252.91,-2.75) node [anchor=north west][inner sep=0.75pt]  [rotate=0]  {$\mathsf{Obj}_{2}$};
\draw (410.45,-2.75) node [anchor=north west][inner sep=0.75pt]  [rotate=0]  {$\mathsf{Obj}_{3}$};
\draw (410.45,176.75) node [anchor=north west][inner sep=0.75pt]  [rotate=0]  {$\mathsf{Obj}_{4}$};
\draw (252.91,176.75) node [anchor=north west][inner sep=0.75pt]  [rotate=0]  {$\mathsf{Obj}_{1}$};
\draw (313.5,34.66) node [anchor=north west][inner sep=0.75pt]  [rotate=-0.03]  {$t_{\textcolor[rgb]{0.82,0.01,0.11}{2} ;13}$};
\draw (358.5,112.91) node [anchor=north west][inner sep=0.75pt]  [rotate=-0.03]  {$t_{\textcolor[rgb]{0.82,0.01,0.11}{3} ;14}$};
\draw (457.95,-2.75) node [anchor=north west][inner sep=0.75pt]  [rotate=0]  {$\mathsf{Obj}_{2}$};
\draw (609.7,-2.75) node [anchor=north west][inner sep=0.75pt]  [rotate=0]  {$\mathsf{Obj}_{3}$};
\draw (609.7,176.75) node [anchor=north west][inner sep=0.75pt]  [rotate=0]  {$\mathsf{Obj}_{4}$};
\draw (457.95,176.75) node [anchor=north west][inner sep=0.75pt]  [rotate=0]  {$\mathsf{Obj}_{1}$};
\draw (543,33.41) node [anchor=north west][inner sep=0.75pt]  [rotate=-0.03]  {$t_{\textcolor[rgb]{0.82,0.01,0.11}{3} ;24}$};
\draw (495.5,113.91) node [anchor=north west][inner sep=0.75pt]  [rotate=-0.03]  {$t_{\textcolor[rgb]{0.82,0.01,0.11}{2} ;14}$};
\draw (438,88.66) node [anchor=north west][inner sep=0.75pt]  [rotate=-0.03]  {\Large $=$};

\end{tikzpicture}